\documentclass[10pt,a4paper,twocolumn]{article}

\usepackage{lineno}
\usepackage[a4paper,top=1.8cm,bottom=2.0cm,left=1.7cm,right=1.7cm,columnsep=0.65cm]{geometry}
\usepackage[T1]{fontenc}
\usepackage[utf8]{inputenc}
\usepackage{lmodern}
\usepackage{microtype}
\usepackage{amsmath,amssymb,bm}
\usepackage{siunitx}
\usepackage{graphicx}
\usepackage{booktabs}
\usepackage{tabularx}
\usepackage{caption}
\usepackage{subcaption}
\usepackage{authblk}
\usepackage[hidelinks]{hyperref}
\usepackage{xcolor}
\usepackage{enumitem}
\usepackage{textcomp}
\usepackage[normalem]{ulem}

\usepackage{titlesec}
\titleformat{\section}{\sffamily\bfseries\large}{\thesection}{0.6em}{}
\titleformat{\subsection}{\sffamily\bfseries\normalsize}{\thesubsection}{0.6em}{}
\titleformat{\subsubsection}{\sffamily\bfseries\normalsize}{\thesubsubsection}{0.6em}{}
\titlespacing*{\section}{0pt}{1.4em}{0.55em}
\titlespacing*{\subsection}{0pt}{1.1em}{0.4em}

\newcommand{\papertitle}{Collective ordering regulates escape in confined active systems}
\newcommand{\corremail}{corresponding.author@example.com}

\begin{document}

\twocolumn[
\begin{@twocolumnfalse}

{\centering
\sffamily
{\LARGE\bfseries \papertitle\par}
\vspace{1.0em}

{\large
Ludivine Sanchez Arias\textsuperscript{1,$\dagger$},
Horacio Serna\textsuperscript{1,2,$\dagger$},
Marco Polin\textsuperscript{1},
Idan Tuval\textsuperscript{1,*}
\par}
\vspace{0.8em}

{\small
\textsuperscript{1} Mediterranean Institute for Advanced Studies (UIB-CSIC), Carrer Miquel Marques 21, Esporles, E-07190, Spain.\\
\textsuperscript{2} Department of Physics, University of the Balearic Islands, Palma 07122, Balearic Islands, Spain.\\
\textsuperscript{$\dagger$} These authors contributed equally to this work.\\
\textsuperscript{*}Corresponding author: \href{mailto:\corremail}{ituval@imedea.uib-csic.es}
\par}
}

\vspace{1.2em}

\noindent{\sffamily\bfseries\large Abstract}\par
\vspace{0.35em}
\noindent
How does collective organization control the escape of active particles from confinement? We investigate this question for microswimmers confined in spherical domains with a narrow aperture. Cell–cell interactions drive the population into a dense, MIPS-like condensed phase that fundamentally reshapes the escape dynamics. The condensate generates two dynamically coupled subpopulations: slowly swimming cells trapped in the condensed phase and fast, freely swimming cells that escape efficiently through the aperture. Continuous non-equilibrium evaporation of the condensate therefore acts as a source of escaping swimmers, producing non-exponential escape kinetics governed by the lifetime of the condensed phase. Once the condensate is depleted, the dynamics cross over to simple exponential decay, characteristic of independent escape. We show how this collective-to-independent transition depends on density, confinement geometry and cell–wall interactions. These results reveal condensate evaporation as a mechanism for regulating escape in confined active matter and provide a physical framework for the collective release of microbial parasites through opercula, where motile zoospores emerge from spherical sporangia.
\vspace{1.4em}
\hrule
\vspace{1.2em}
\end{@twocolumnfalse}
]

\begin{figure*}[ht]
  \centering
  \includegraphics[width=1.0\textwidth]{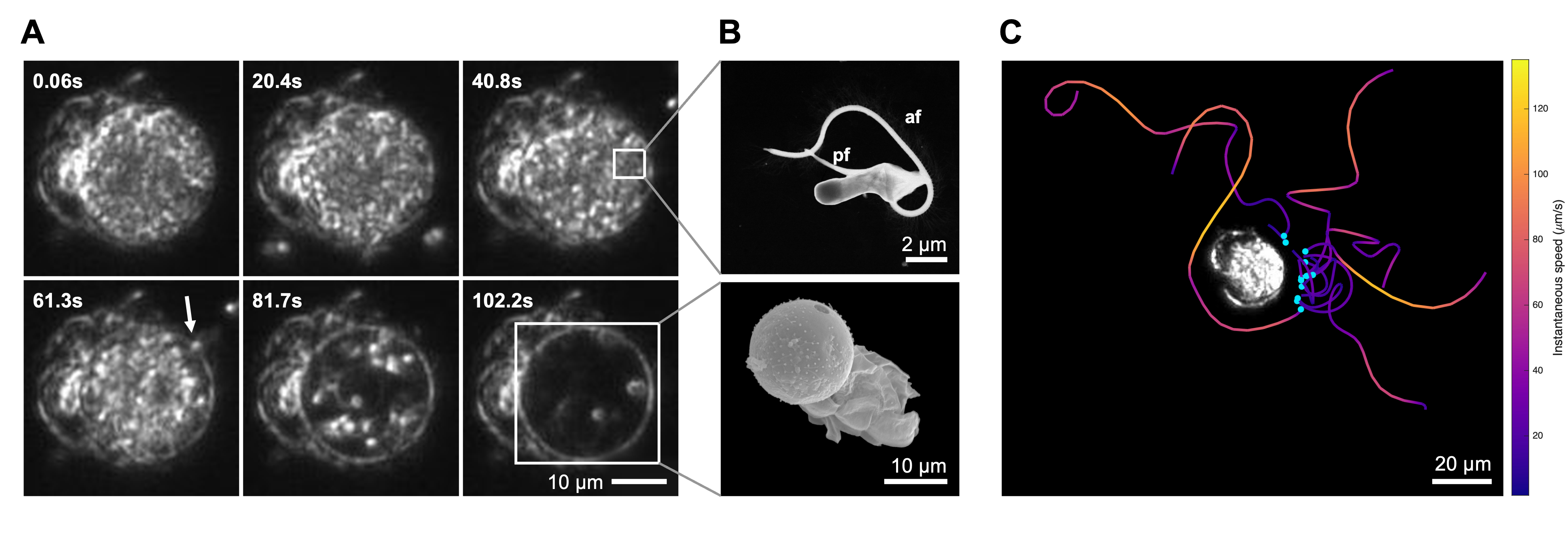}
  \caption{\textbf{Sporangium emptying and motility of \textit{P. sinerae}.}
  \textbf{A.} Representative time-lapse images showing sporangium emptying following exposure to filtered exudates of the dinoflagellate host. The arrow indicates the operculum. White boxes mark the regions corresponding to the electron micrographs in B.
  \textbf{B.} Electron micrographs of \textit{P. sinerae}. Top: scanning transmission electron microscopy (STEM) image of a negatively stained zoospore, showing the cell body and the anterior (af) and posterior (pf) flagella. Bottom: scanning electron microscopy (SEM) image of a sporangium still attached to the remains of its host cell (crumpled material on the right).
  \textbf{C.} Representative trajectories of \textit{P. sinerae} cells following release from the sporangium, superimposed on the first frame of the corresponding video. Trajectories are colored according to instantaneous swimming speed ($\mu$m/s). Cyan dots mark the first detected position of each trajectory.
  Scale bars: A, 10~$\mu$m; B, 2~$\mu$m (top) and 10~$\mu$m (bottom); C, 20~$\mu$m.}
  \label{fig:ExperimentalResults1}
\end{figure*}

\section{Introduction}

Getting out is not always as simple as finding the exit. Escape from a confined domain through a localized aperture is a generic transport problem, classically formulated as the “narrow-escape problem”~\cite{schuss2007narrow,benichou2008narrow}. For passive particles, escape is driven by thermal fluctuations and diffusion: particles wander through the domain until they encounter the opening, with the dynamics determined by the geometry of the enclosure and the size and location of the exit~\cite{singer2006narrow,cheviakov2010asymptotic}. Active particles, by contrast, propel themselves through the domain, generating persistent motion that can fundamentally alter their access to the exit~\cite{bechinger2016active}. Self-propulsion can also lead to accumulation at confining boundaries, reshaping how particles encounter and cross localized openings~\cite{elgeti2013wall,fily2014dynamics,ostapenko2018curvature}. Existing studies of active escape have largely focused on individual microswimmers or dilute suspensions~\cite{paoluzzi2020narrow,souzy2022microbial,kumar2023escape}. At higher densities, however, interactions between active particles can generate collective organization, fundamentally changing the spatial distribution and dynamics of the confined population~\cite{wioland2013confinement}. In two-dimensional models, such interactions can produce non-exponential escape through a small opening~\cite{olsen2020escape}, or cause particles captured in a potential trap to condense and escape as a single unit~\cite{aranson2022confinement}. Escape may therefore depend not only on how individual particles reach the exit, but also on how the population organizes within the chamber.

Confined active matter can develop collective states ranging from orientationally ordered phases, such as nematic states~\cite{keber2014topology,duclos2017topological}, to density inhomogeneities associated with motility-induced phase separation (MIPS)~\cite{buttinoni2013dynamical,cates2015motility}. These structures can profoundly alter transport by modifying local densities, orientational correlations and particle dynamics near boundaries. A MIPS-like condensate, for instance, could obstruct access to an aperture or act as a reservoir that continuously supplies particles towards it, depending on how it couples to the confining geometry. Whether collective organization facilitates or hinders escape is therefore not obvious \textit{a priori}. It depends on the spatio-temporal structures that emerge within the population, and their influence on transport through the opening. Understanding these mechanisms requires going beyond the single-particle picture to establish how self-propulsion, interparticle interactions and boundary geometry jointly govern escape in many-particle systems.

A particularly striking biological example occurs during the release of motile zoospores from the spherical sporangia of parasitic protists such as \textit{Parvilucifera sinerae}~\cite{figueroa2008description,garces2013parvilucifera,jeon2018revisiting}. Each sporangium confines hundreds of zoospores within a rigid spherical chamber $20.3 \pm 2.2\,\mu\text{m}$ in diameter, typically with a single $2.4 \pm 0.2\,\mu\text{m}$-wide opening, the operculum. At maturity, the population is released through this narrow aperture, a process essential for parasite transmission and dispersal~\cite{garces2013host,alacid2015new}. This system thus presents a natural collective narrow-escape problem: a dense population of self-propelled cells must exit a confined domain through an opening much smaller than the chamber itself. How such a large population escapes through such a small opening, and whether collective organization facilitates or hinders its release, remains an intriguing open question.

Here, we combine experiments on \textit{P. sinerae} zoospores escape with an interacting active-particle model to uncover mechanistic insights on the system and thus establishing a feasible physical mechanism governing collective escape. We show that escape is initially non-exponential in both the experimental and simulated systems, inconsistent with the independent escape of non-interacting swimmers. Instead, the simulations reveal that cell-cell interactions drive the population into a dense, MIPS-like condensate, which gives rise to two dynamically coupled subpopulations inside the sporangium: slowly swimming cells trapped within the condensate and fast, freely swimming cells that escape efficiently through the aperture. The experimentally measured escaping speeds reveal a similar two-subpopulation decomposition, with the speed distribution showing a strong statistical correlation with that predicted by the model inside the sporangium. Simulations demonstrate that continuous evaporation of the condensate replenishes the fast-escaping population, making the escape dynamics dependent on the lifetime of the condensed phase rather than on the independent escape of individual swimmers. On the other hand, the experiments show that the slow subpopulation decays in time as the condensate does, disclosing compatible time scales and bridging the collective dynamics inside the sporangium with those at escape. Once the condensate is depleted, the dynamics cross over to simple exponential decay, characteristic of independent escape. This transition emerges from the interplay between spherical confinement, steric cell-cell interactions and wall alignment, with the latter determining both condensate formation and its coupling to the aperture. These results identify condensate evaporation as a mechanism for regulating escape in confined active matter and provide a physical framework for understanding the collective release of microbial parasites through opercula.

\begin{figure*}[t]
  \centering
  \includegraphics[width=1\textwidth]{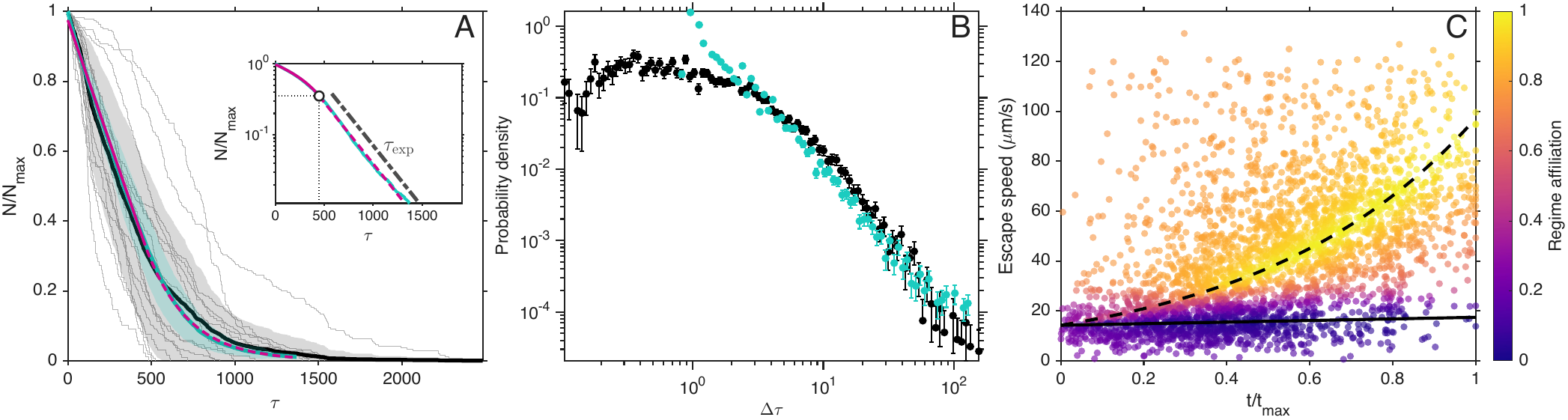}
  \caption{\textbf{Escape regimes and temporal statistics of escape events.}
\textbf{A.} Fraction of zoospores remaining inside the sporangium, $N/N_{\max}$, versus dimensionless time $\tau$, for experiments (black, $n=15$) and simulations (teal, $n=30$). $\tau$ counts the body lengths swum. For experiments it accumulates each inter-escape interval weighted by the measured escape speeds and rescaled by the zoospore length, $\ell_{\mathrm{exp}} = 5.46~\mu$m. For simulations, $\tau = t\,v_a/\ell_{\mathrm{sim}}$, with $v_a = 55.53~\mu$m\,s$^{-1}$ and $\ell_{\mathrm{sim}} = 3\sigma_0 = 5.25~\mu$m (see Methods \ref{s:Tau}). Shaded regions indicate $\pm1$ standard deviation and thin grey lines show individual experimental replicates. Magenta lines are a linear--exponential fit to the simulation mean. Inset: the same fit on a semi-logarithmic scale. The white circle marks the linear-to-exponential transition, and the dash-dotted line is a pure-exponential guide.
\textbf{B.} Probability density of the inter-escape interval, $\Delta\tau$, for the same experiments (black) and simulations (teal) as in A. Error bars indicate Poisson counting errors. Simulation parameters: $\phi_0 = 0.40$, $F_{\mathrm{drag}}\sigma_0/\epsilon_0 = 50$, $K_W/\epsilon_0 = 250$.
\textbf{C.} Escape speed as a function of normalized escape time, $t/t_{\max}$, where $t_{\max}$ is the time of the last escape detected in each sporangium. Each point represents an escape event. The color scale (regime affiliation) indicates whether an event is closer to the steady (0) or the accelerating (1) escape regime. The solid black line is a linear fit to the steady population, $v = 14.2 + 3.2\,t/t_{\max}~\mu\mathrm{m\,s^{-1}}$. The dashed black line is an exponential fit to the accelerating population, $v = 14.2\,\exp(1.92\,t/t_{\max})~\mu\mathrm{m\,s^{-1}}$.}
\label{fig:ExperimentalResults2}
\end{figure*}

\section{Results}

\subsection{Collective escape from a spherical sporangium}\label{s:experimental-escape}

Mature sporangia of \textit{P. sinerae} are rigid, nearly spherical chambers (diameter $\sim 20~\mu$m) that often bear a single narrow opening, the operculum (diameter $\sim 2~\mu$m), and are packed with biflagellate zoospores (Fig.~\ref{fig:ExperimentalResults1}A,B and Supplementary Video 1). Each zoospore has an elongated cell body ($\approx 5.5 \times 1.8~\mu$m), with an anterior and a posterior flagellum. Upon stimulation with dimethylsulfoniopropionate (DMSP), the zoospores become motile and leave the sporangium through this aperture (Fig.~\ref{fig:ExperimentalResults1}A,C). We tracked 15 independent sporangia, yielding 3,477 escape events (see Supplementary Video 2). Outside the sporangium, cells follow persistent trajectories, sometimes exhibiting sudden reorientation, with instantaneous speeds spanning nearly two orders of magnitude, from 1.8 to 135~$\mu$m~s$^{-1}$ (Fig.~\ref{fig:ExperimentalResults1}C).

In order to characterise the emptying process, we measured the time of each escape event and the swimming speed of the escaping cell, defined as its mean speed over the first three tracked positions. We then reconstructed the time evolution $N(t)$ of the number of parasites  within the sporangium, as it emptied. Each sporangium released a number of zoospores $N_{\max}$ between 94 and 573 (median 186), and the emptying time varied more than five-fold, from $\tau \approx 480$ to $2.5\times10^3$ body lengths (Fig.~\ref{fig:ExperimentalResults2}A). The mean $N(t)/N_{\max}$ does not follow a single exponential: it decays relatively rapidly during the first part of the release, before developing a long tail as the last cells leave. The distribution of inter-escape intervals, $\Delta\tau$, spans more than three decades (Fig.~\ref{fig:ExperimentalResults2}B). Together, these observations are inconsistent with a sequence of independent escape events occurring at a constant rate.

\begin{figure*}[t]
  \centering
  \includegraphics[width = 0.8\textwidth]{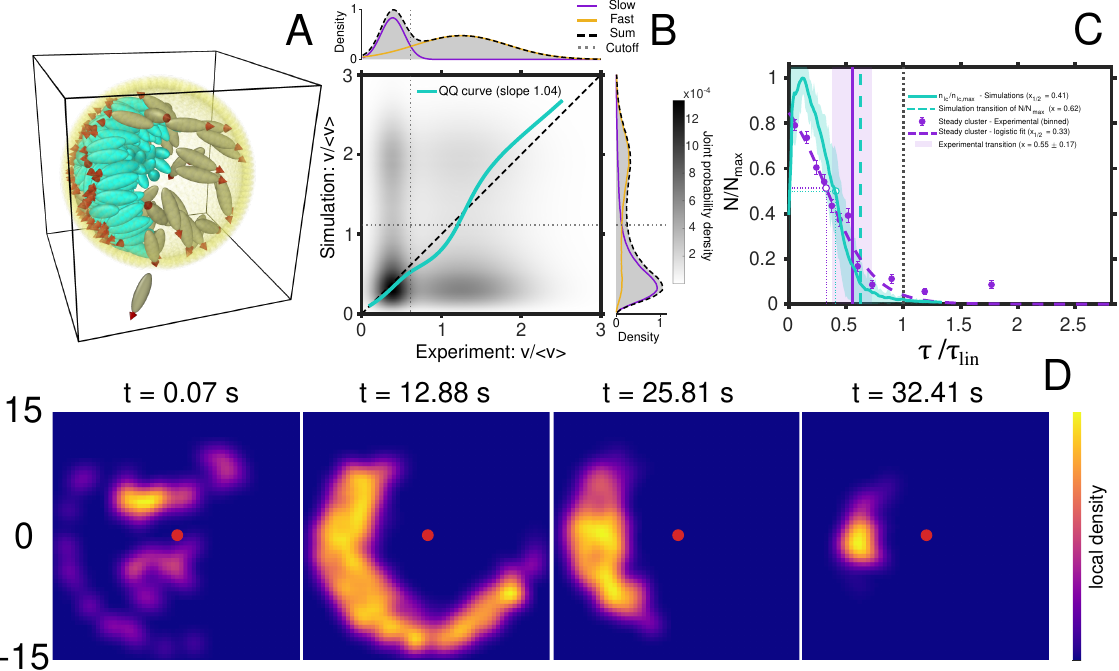}
 \caption{\textbf{MIPS-like condensate evaporation determines the escaping regime of confined active particles}. 
 \textbf{A.} A representative snapshot from simulations, showing particles belonging to the largest cluster colored in teal.
 \textbf{B.} Joint probability density map of experimental versus simulated swimming speeds, rescaled by their respective mean speeds $\langle v \rangle$. The dashed line shows $y=x$ and the cyan curve shows the quantile–quantile (QQ) relationship (slope 1.04), demonstrating qualitative agreement between experimental and simulation results. Marginal distributions are shown along the top (experiments) and right (simulations) axes, decomposed into steady (purple) and fast (yellow) subpopulations using Gaussian mixture modeling, with the separation threshold $v_{sep}$ indicated by dotted lines. 
 \textbf{C.} Dissolution of the MIPS-like condensate and fading of the slow escaping subpopulation on a common dimensionless time, $\tau/\tau_{\mathrm{lin}}$, where $\tau_{\mathrm{lin}}$ is the inverse slope of the linear regime of the linear--exponential fit to $N/N_{\max}$ (each experimental sporangium by its own fit, simulations by the fit to their mean; see Methods~\ref{s:Tau}). Teal: normalized size of the largest cluster, $n_{\mathrm{lc}}/n_{\mathrm{lc,max}}$ (simulations, mean $\pm$ s.d.). Violet points: fraction of escapes belonging to the slow subpopulation ($v < v_{\mathrm{sep}}$), in bins containing equal numbers of escapes, with binomial errors; dashed violet line: logistic fit. Open circles mark half-decay points. Dashed teal line and violet band: linear-to-exponential transition in simulations ($\tau/\tau_{\mathrm{lin}} = 0.62$) and experiments ($\tau/\tau_{\mathrm{lin}} = 0.55 \pm 0.17$, mean $\pm$ s.d. over 15 sporangia), respectively. 
 \textbf{D.} Time evolution of the local density of the largest cluster, projected onto a plane using a Lambert azimuthal equal-area projection centered at the operculum (orange dot).}
  \label{fig:MIPS-Dynamics}
\end{figure*}

The escape-speed distribution provides further evidence of heterogeneous release dynamics. Escape speeds (n=3,220) are broadly distributed (mean $40.9\pm26.2~\mu$m~s$^{-1}$; median $36.5~\mu$m~s$^{-1}$) and are well described by a two-component Gaussian mixture (Fig.~\ref{fig:MIPS-Dynamics}B). Using the crossing point of the two components, $v_{\mathrm{sep}}=25.6~\mu$m~s$^{-1}$, we classify events as slow ($v<v_{\mathrm{sep}}$, 36\% of escapes) or fast ($v\geq v_{\mathrm{sep}}$, 64\%). The slow component is narrowly distributed, with a mean speed of $15.4\pm5.5~\mu$m~s$^{-1}$, whereas the fast component is almost four times faster and more broadly distributed ($55.5\pm21.8~\mu$m~s$^{-1}$). These two populations also evolve differently during release (Fig.~\ref{fig:ExperimentalResults2}C). Slow escape speeds remain nearly constant, while fast escapes become progressively faster, with their median speed increasing from approximately 38 to 65~$\mu$m~s$^{-1}$ between the first fifth of the release and the last. The relative abundance of the two populations changes even more markedly with time: slow escapes account for 81\% of events during the first tenth of the release, but only 6\% during the last tenth. The two populations become equally likely at $t/t_{\max}\approx0.35$.

Thus, escape is both non-exponential and non-stationary, with the composition of the escaping population shifting from slow- to fast-dominated. This suggests a mechanism coupling escape to the internal organization of the confined population, rather than to the independent search of individual swimmers for the aperture.

\begin{figure*}[t]
  \centering    \includegraphics[width = 0.9\textwidth]{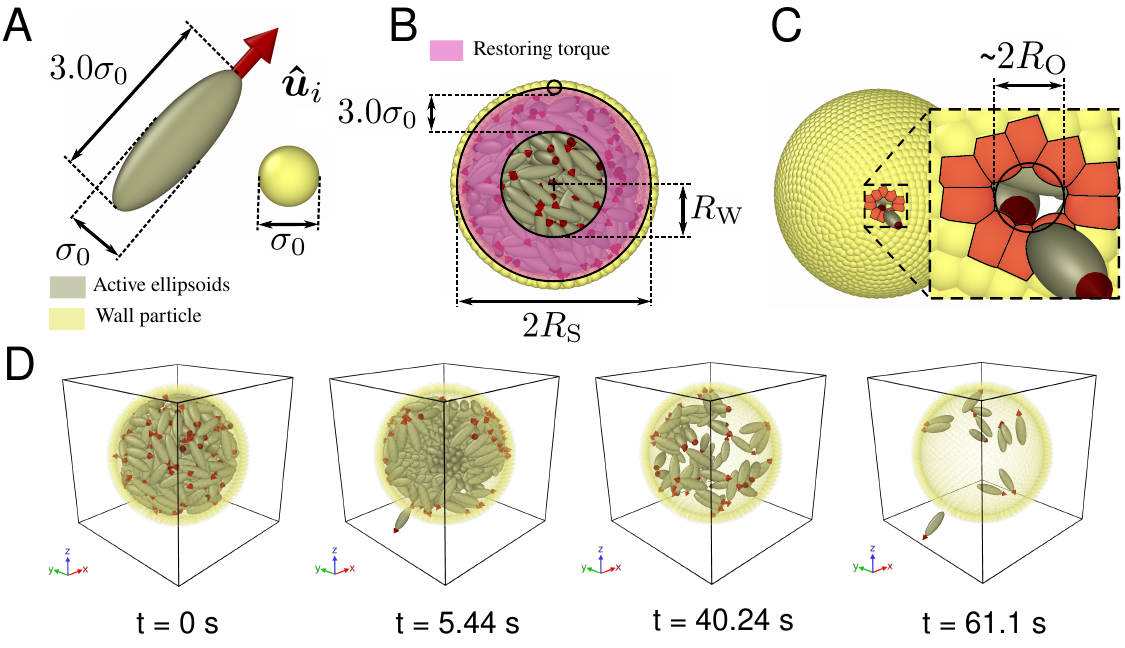}
  \caption{\textbf{Simulation set up.} \textbf{A.} Scheme of the coarse grained zoospores in the shape of active ellipsoids (muted olive) with aspect ratio, $\kappa = 3.0$, and the particles constituting the sporangium (pale yellow). The red arrow represents the self-propulsion axis , $\hat{u}_i$ of the active ellipsoid. \textbf{B.} Side view of the cross-section of the zoospores-sporangium system, showing in light magenta the region inside which cell-wall interactions act represented as a restoring torque that tend to align the active particles with the positive radial direction. \textbf{C.} Outside view of the sporangium showing wall particles distributed in a Fibonacci spiral on its surface. Zoom in at the operculum, highlighting the boundary wall particles in red. \textbf{D.} Selected snapshots from simulations at different times.}
  \label{fig:SimulationSetUp}
\end{figure*}

\subsection{A minimal active-particle model captures collective escape}

To identify the physical ingredients underlying these observations, we developed a minimal model in which the sporangium is represented as a rigid spherical chamber with a single narrow aperture, and the zoospores as self-propelled, finite-sized prolate ellipsoids (Fig.~\ref{fig:SimulationSetUp}). We use ellipsoids rather than spheres because the measured aspect ratio of the zoospore cell body is $\kappa_{\mathrm{exp}}\approx3.1$. This elongation affects both particle packing and orientational dynamics, introducing anisotropic steric interactions that cannot be captured by spherical particles ~\cite{wensink2008aggregation,vandamme2019interparticle,bar2020self}.

The particles undergo overdamped Brownian dynamics, with self-propulsion along their major axes, anisotropic translational and rotational diffusion, and purely repulsive steric interactions between cells and with the chamber wall. No explicit attraction, chemical signalling or hydrodynamic interactions are included, and all particles have the same self-propulsion speed. Two additional effective ingredients represent interactions with the boundary. First, a restoring torque of strength $K_W$ biases the swimming direction towards the local outward normal near the chamber wall (see Fig. \ref{fig:SimulationSetUp}B and Section \ref{s:torque}), motivated by the tendency of zoospores to point towards the wall when few cells are present. Second, a localized drag force, $F_{\mathrm{drag}}$, accounts for the resistance to passage through the operculum (see Section \ref{s:localizedfriction}). These effective terms allow us to capture the influence of wall alignment and aperture resistance without explicitly resolving their microscopic origins.

The dynamics are governed by five main dimensionless control parameters: the initial parasites volume fraction within the sporangium, $\phi_0$, which quantifies crowding; their swimming Péclet number \cite{theers2018clustering,qi2022emergence},
\begin{equation}
\mathrm{Pe}=\frac{v_a}{3\sigma_0 D_{R,\perp}},
\end{equation}
which compares self-propulsion with rotational diffusion; the aperture size, $2R_O$ (see Fig. \ref{fig:SimulationSetUp}C); and the dimensionless wall-alignment and aperture-drag strengths, $K_W/\epsilon_0$ and $F_{\mathrm{drag}}\sigma_0/\epsilon_0$, respectively. Here, $v_a$ is the self-propulsion speed, $D_{R,\perp}$ is the rotational diffusion coefficient governing reorientation of the long axis, and $\epsilon_0=k_BT$. The experimentally constrained parameters give $\mathrm{Pe}\approx3\times10^2$, corresponding to a persistence length approximately 30 times the sporangium diameter. Particle orientations are therefore randomized primarily through collisions with neighbouring cells and the chamber wall, rather than by rotational diffusion. We keep the particle geometry, propulsion and diffusion properties, and chamber geometry fixed at their experimentally motivated values, and focus on $\phi_0$, $F_{\mathrm{drag}}$ and $K_W$ (see Section \ref{s:simulations_methods} and Fig. S1 of the SI).

We selected a representative parameter set by comparing the simulated and experimental emptying curves and inter-escape-time distributions (Fig.~\ref{fig:ExperimentalResults2}A,B). The values $\phi_0=0.40$, $F_{\mathrm{drag}}\sigma_0/\epsilon_0=50$ and $K_W/\epsilon_0=250$ provide good agreement with the main features of the experimental dynamics (see Fig S1 of SI). The initial volume fraction is consistent with the experimental estimate, $\phi_0=0.5\pm0.2$, and the simulated chamber diameter ($23.6~\mu$m) is close to the measured sporangium diameter ($20.3\pm2.2~\mu$m). In particular, the model reproduces the initial linear decay of $N/N_{\max}$ followed by an exponential regime (see Fig. \ref{fig:ExperimentalResults2}A Fig. S2 and S3 of the SI ), as well as the broad distribution of inter-escape intervals (see Fig. \ref{fig:ExperimentalResults2}B). The simulations do not reproduce the very shortest experimental intervals, which fall below the characteristic time required for a model particle to swim one body length. Such events may reflect faster-than-average individual swimming, multiple opercula opening, or the detection of consecutive escapes at very short intervals. 

The model therefore captures the main features of the measured escape dynamics while providing mechanistically plausible estimates of the internal organization of the confined population, which cannot be resolved in our experiments. Fig \ref{fig:SimulationSetUp}D presents representative snapshots of the simulated trajectories as time passes. A simulation video of the emptying process can be found in the Supplementary Video 3. 

\subsection{Spontaneous emergence of a MIPS-like condensate}

We next used the parametrized model to examine how the zoospores organize inside the sporangium. Starting from a random configuration, the particles rapidly form a dense, non-equilibrium condensed phase: a high-density cluster in which the ellipsoids are packed with a preferred orientation pointing towards the inner surface of the chamber (Fig.~\ref{fig:MIPS-Dynamics}A). The particles in this cluster are effectively trapped by the combined effects of wall alignment, spherical confinement and steric interactions with neighbouring cells. Their persistent orientation towards the wall, together with crowding, results in low swimming speeds within the condensate.

The dense cluster coexists with a dilute population of fast-moving particles that explore the inner surface of the sporangium (Fig.~\ref{fig:MIPS-Dynamics}A and Supplementary Video 4 ). The local-density distribution exhibits two distinct peaks, corresponding to the dense and dilute phases, as expected for motility-induced phase separation (MIPS) \cite{cates2015motility, martin2021characterization, iyer2023dynamics}. This segregation is absent in the passive case ($v_a=0$ and $K_W=0$; Fig. S4 of SI). Because particles continuously leave through the operculum, however, the dense phase is transient rather than stationary. We therefore refer to it as a MIPS-like condensate.

This organization naturally generates two dynamically distinct subpopulations: slow particles belonging to the condensate and fast particles in the dilute phase. The simulated speed distributions of these two populations are clearly separated (Fig.~\ref{fig:MIPS-Dynamics}B). The experimental escape-speed distribution also exhibits two peaks, corresponding to the slow and fast populations identified in Section \ref{s:experimental-escape} (see Fig. \ref{fig:ExperimentalResults2}C). Although experimental and simulated speeds are measured in different locations and differ quantitatively, their distributions have a strikingly similar shape when normalized by their respective mean speeds. A quantile--quantile comparison gives a slope of 1.04, indicating close agreement between the two distributions (Fig.~\ref{fig:MIPS-Dynamics}B).

The absolute speeds are lower in the simulations: the mean speed of condensate particles is $11.8~\mu$m~s$^{-1}$, compared with $15.4~\mu$m~s$^{-1}$ for experimental slow escapes, while free particles in the simulations move at $29.4~\mu$m~s$^{-1}$, compared with $55.5~\mu$m~s$^{-1}$ for experimental fast escapes. This discrepancy may reflect the effective slowing of particles inside the sporangium through wall friction, interactions within the condensate and encounters with other particles in the dilute phase. The close agreement between the normalized distributions nevertheless suggests that the two escape-speed populations are related to the distinct dynamical environments predicted by the model. In this interpretation, the slow component reflects cells emerging from, or influenced by, the dense phase, whereas the fast component more closely represents freely swimming zoospores. This connection remains an inference, since the organization and swimming speeds of cells inside the sporangium cannot be measured directly.

\subsection{Condensate evaporation governs escape kinetics}

The two subpopulations are dynamically coupled: the dense condensate continuously releases particles into the dilute phase, from which they can reach and pass through the aperture. The condensate therefore acts as a reservoir of escape-ready swimmers. As particles leave the chamber, the condensate progressively shrinks, transferring particles into the free phase until it is largely depleted. This non-equilibrium evaporation provides a mechanism for the two-stage escape kinetics.

To quantify this process, we followed the size of the largest cluster, $n_{\mathrm{lc}}$, and compared its evolution with the escape dynamics using the dimensionless time $\tau/\tau_{\mathrm{lin}}$, where $\tau_{\mathrm{lin}}$ is the inverse slope of the initial linear regime of the emptying curve (Fig.~\ref{fig:MIPS-Dynamics}C). The condensate forms within the first few seconds and then decreases steadily as particles are released into the dilute phase and escape. In the simulations, the transition from linear to exponential emptying occurs at $\tau/\tau_{\mathrm{lin}}\approx0.62$, by which point 91\% of the initial condensate has evaporated. The experimental transition occurs at a comparable time, $\tau/\tau_{\mathrm{lin}}=0.55\pm0.17$ (mean $\pm$ s.d., $n=15$). Thus, the initial linear regime is sustained while the condensate supplies particles to the free phase; once this reservoir is largely depleted, the remaining particles escape independently and the emptying dynamics become exponential.

The experimental slow subpopulation also fades over this same timescale (Fig.~\ref{fig:MIPS-Dynamics}C). Its relative abundance decreases progressively, with the fraction of slow escapes falling to half its initial level at $\tau/\tau_{\mathrm{lin}}\approx0.33$. This is consistent with the simulated condensate shrinking, although the two timescales do not coincide exactly: one measures the composition of the escaping population, while the other tracks a structure inside the chamber that, at the moment, would not be directly observable experimentally. The correspondence between the disappearance of slow escapes and the simulated condensate depletion nevertheless supports the proposed evaporation mechanism. Fig. \ref{fig:MIPS-Dynamics}D presents the local density evolution of the MIPS-like condensate (largest cluster inside the sporangium), illustrating its formation and subsequent evaporation (see Section \ref{s:Lambert} and Supplementary Video 5).

The model thus connects three features of the release: the formation of a dense, slowly moving population; its progressive depletion as particles enter a fast, dilute phase; and the crossover from approximately constant escape flux to exponential decay. During the collective regime, the condensate maintains a supply of fast swimmers that can escape through the aperture, producing a near-linear decrease in the number of cells remaining. Once this supply is exhausted, escape is governed by the independent dynamics of the remaining particles.

\begin{figure}[t]
  \centering
  \includegraphics[width = 0.35\textwidth]{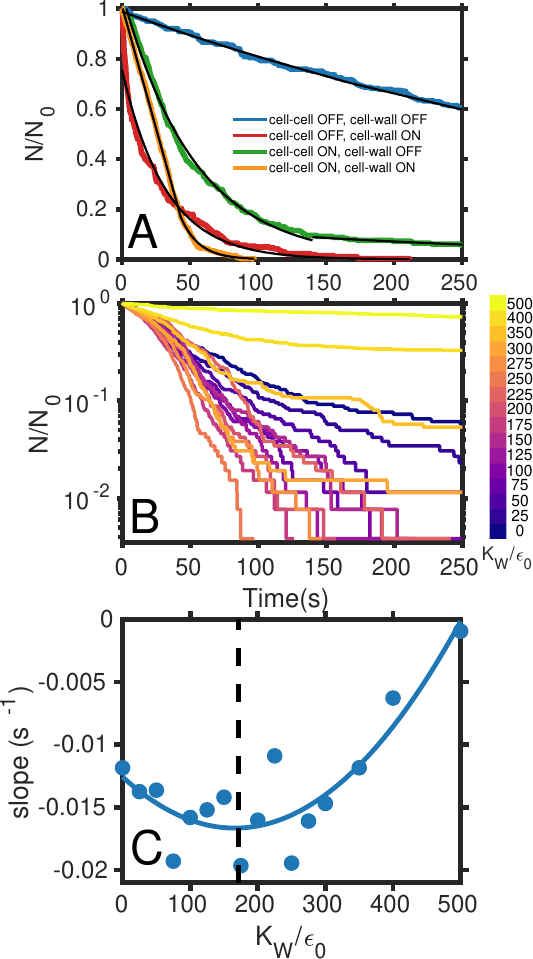}
  \caption{\textbf{The influence of cell-cell and cell-wall interactions.} \textbf{A.} Evolution of the normalized number of active particles inside the sporangium, $N/N_0$, under different cell-cell and cell-wall interaction conditions. When cell-wall interactions are ON, $K_W/\epsilon_0 = 250$. The solid black lines are fits to the data: OFF-OFF, $y = 0.99\exp(-0.002t)$; OFF-ON, $y = 0.75\exp(-0.03t)$; ON-OFF, $y = 1.06\exp(-0.02t)$ for $t<140s$ and $y = 0.15\exp(-0.004t)$ for $t>140s$; ON-ON, $y = -0.02t + 1.01$ for $t<43s$ and $y = 4.0\exp(-0.07t$) for $t>43s$
  \textbf{B.} Evolution of $N/N_0$ upon changes in the torsion constant, $K_W/\epsilon_0$, of the cell-wall restoring torque. \textbf{C.} The slope of the linear escaping regime at short times as a function of $K_W/\epsilon_0$.The solid blue line is a quadratic fit to the data. The dashed black line is the position of the minimum predicted by the fitted model.}
  \label{fig:InteractionsTorque}
\end{figure}

\subsection{Boundary interactions regulate collective escape}

Having identified the condensate as the origin of the non-exponential regime, we used the model to determine how cell--cell and cell--wall interactions jointly control escape. Figure~\ref{fig:InteractionsTorque}A compares four limiting cases. When particles neither interact with one another nor align with the wall, escape is very slow and the sporangium does not empty within the simulated time. Turning on wall alignment while keeping particles non-interacting substantially accelerates escape, leading to an exponential decay and an emptying time of approximately 210~s. In contrast, steric interactions without wall alignment do not produce efficient escape: approximately 7\% of particles remain inside after 250~s. In this case, the particles form a large, coherently moving flock along the inner surface of the chamber (see Fig. S5 and Supplementary Video 6). The flock progressively shrinks and fragments as particles escape, but its collective motion does not deliver all particles to the aperture efficiently. Flock formation also reflects on the initial exponential decay that contrasts with the the linear one observed with wall alignment.

When both cell--cell and cell--wall interactions are included, the system develops the transient MIPS-like condensate described above. Escape is initially slower than in the non-interacting system with wall alignment, reflecting the trapping of particles in the dense phase. However, after the condensate has largely dissolved, the remaining particles escape rapidly, and the sporangium empties in approximately 100~s. Thus, despite initially slowing the release, collective organization ultimately accelerates the overall emptying process compared with non-interacting particles under the same wall-alignment conditions.

The effect of wall alignment is non-monotonic (Fig.~\ref{fig:InteractionsTorque}B,C). When $K_W$ is small, particles tend to swim tangentially along the inner surface and can pass over the operculum without escaping, slightly hindering release. At very strong alignment ($K_W/\epsilon_0\geq400$), particles point almost perfectly towards the wall and become trapped in highly persistent, densely packed clusters. These clusters are effectively immobile and should be distinguished from the MIPS-like condensate, since they do not coexist with a dilute phase. At intermediate alignment, particles adopt orientations that allow them to explore the inner surface while still escaping efficiently when they encounter the operculum. In this regime, the MIPS-like condensate coexists with a freely swimming population and acts as a reservoir that sustains escape.

The initial escape rate is maximal around $K_W/\epsilon_0\approx175$, as estimated from the minimum in the slope of the linear regime (Fig.~\ref{fig:InteractionsTorque}C). The total emptying time, however, is shortest at $K_W/\epsilon_0=250$, the value used in our parametrized model (Fig.~\ref{fig:InteractionsTorque}B). This value also reproduces the experimental escape kinetics. The results therefore indicate that efficient collective escape requires an intermediate degree of wall alignment: too little alignment favours coherent motion that can bypass the aperture, whereas too much alignment immobilizes particles against the boundary. Between these limits, wall interactions promote the formation of a transient condensate while maintaining a mobile population that can explore the chamber and escape. Thus, the boundary is not merely a passive constraint: it is the way active particles interact with it that regulates how collective organization couples to transport through the aperture.

\section{Discussion}

We have shown that the release of \textit{P. sinerae} zoospores through the operculum is not a sequence of independent escape events. Instead, the emptying kinetics are initially linear and then become exponential, while the escaping population shifts from slow to fast swimmers as the sporangium empties. A minimal model of repulsive active ellipsoids with effective alignment to the chamber wall reproduces these features. It identifies a transient MIPS-like condensate inside the chamber, which progressively evaporates into a dilute, fast-moving population that feeds the aperture. This picture reveals how collective organization can regulate escape from confinement. Below, we discuss the physical principles underlying this mechanism, its potential biological implications and the directions it opens for further investigation.

\subsection{Collective order turns the confined population into a reservoir}

Steric interactions between self-propelled particles do more than deflect individual trajectories: together with wall alignment, they reorganize the population into two coexisting phases ~\cite{cates2015motility,martin2021characterization}. The condensate is dense, slow and spatially persistent. Particles within it are effectively trapped by their orientation towards the wall and interactions with their neighbours. The coexisting dilute phase is fast-moving and provides the population that can reach the operculum.

Escape is therefore governed by a sequence of coupled processes---release from the condensate, exploration by free swimmers and passage through the aperture---rather than by each particle independently searching for the exit. Unlike classical MIPS, however, this coexistence is transient ~\cite{levis2017active,hermann2019phase}. Particles continuously leave the chamber, the condensate is not replenished, and its lifetime sets the duration of the collective escape regime. The confined population thus acts as a dynamic reservoir for the escape process.

\subsection{Escape can be limited by the supply of escape-ready swimmers}

While the condensate persists, the number of escaping particles per unit time remains approximately constant, producing the initial linear decay of $N/N_{\max}$. A constant escape flux, largely independent of the number of particles remaining in the chamber, is characteristic of a supply-limited process: evaporation maintains the dilute population, which in turn sustains the flux through the aperture. Once the condensate has largely evaporated, this supply diminishes, and the remaining particles escape independently, giving rise to exponential kinetics. Consistent with this interpretation, the linear-to-exponential transition occurs at comparable times in experiments and simulations when time is normalized by each system's initial emptying scale ($\tau/\tau_{\mathrm{lin}}=0.55\pm0.17$ and $\approx0.62$, respectively). In the simulations, this transition occurs after approximately 91\% of the condensate has evaporated (Fig.~\ref{fig:MIPS-Dynamics}C).

The experimental slow subpopulation also fades over this period: its relative abundance falls by half at $\tau/\tau_{\mathrm{lin}}\approx0.33$, compared with $\approx0.41$ for the simulated condensate size (Fig.~\ref{fig:MIPS-Dynamics}C). These timescales need not coincide exactly, since they describe different observables: the composition of escaping cells and the size of a structure inside the chamber that, if present, cannot be imaged directly. Nevertheless, the progressive shift from slow- to fast-dominated escapes is consistent with the proposed cluster-evaporation mechanism.

A steady escape rate could, in principle, have another origin: the operculum itself might act as a bottleneck, with cells queuing and passing through one at a time. Such jamming occurs when dense microswimmers are driven towards a constriction. For example, when the opening is comparable to cell size, \textit{Chlamydomonas} cells escape in bursts separated by blockages with power-law distributed durations, whereas wider openings sustain a steady flux ~\cite{alam2022active}. The two mechanisms make different predictions. If cells queue at the operculum, increasing the opening size or adding further exits should accelerate escape. If, instead, the rate is set by the condensate's release of free swimmers, these changes should have a more limited effect. In our experiments, sporangia in which several opercula appeared to open did not empty noticeably faster (median $\tau_{\mathrm{lin}}=137$~s vs. $159$~s; see Fig. S6 of the SI). This observation supports a supply-limited mechanism in which the bottleneck is not passage through the aperture. The condensate-based emptying dynamic emerging in the simulations is a physically plausible way to generate such mechanism.

\subsection{Boundary interactions determine whether collective order helps or hinders escape}

Collective organization is not intrinsically beneficial for escape; its effect depends on how it couples to the confining boundary (Fig.~\ref{fig:InteractionsTorque}). Without wall alignment, interacting ellipsoids form a flock that moves along the inner surface (see Supplementary Video 6 and Fig. S5), and the sporangium does not fully empty within a reasonable amount of time. Instead, with very strong alignment, particles form densely packed, effectively immobile clusters against the wall, and escape is again strongly hindered. Only at intermediate alignment does a mobile, dilute phase coexist with a MIPS-like condensate that acts as a reservoir. In this regime, the sporangium empties in approximately half the time required for non-interacting particles with the same wall alignment ($\approx100$ versus $\approx210$~s).

That a population which initially forms a slow, trapped condensate can ultimately empty faster than a non-interacting one is counterintuitive. We propose that collisions play an enabling role. The alignment torque tends to pin particles against the wall, pointing outwards, where weak rotational noise may be insufficient to reorient them. Non-interacting particles can therefore remain trapped for long periods. In the interacting system, collisions with neighbouring particles can dislodge them, keeping them moving along the wall and searching for the exit (Supplementary Video 7). The condensate may further facilitate escape by occupying part of the inner surface, thereby reducing the area explored by free swimmers and increasing their encounter rate with the operculum, provided that it does not itself obstruct the opening (Fig.~\ref{fig:MIPS-Dynamics}D). By retaining most particles in the dense phase, it may also prevent excessive crowding in the dilute phase and help preserve the mobility of free swimmers.

More generally, these results show that collective order in confined active matter cannot be understood independently of boundary conditions. This is consistent with the strong influence of curvature and confinement on MIPS in active particles on curved surfaces ~\cite{iyer2023dynamics}. The same interactions that create a useful reservoir when cells align with the wall can instead produce flocks that sweep past the exit when alignment is absent. Boundary interactions therefore determine whether collective organization promotes or hinders transport.

\subsection{Biological implications}

Experimentally, zoospore release through the operculum is non-exponential and non-stationary: slow cells dominate early escape, while fast cells become increasingly prevalent as the sporangium empties. The model provides a possible mechanism for these observations. High initial density, spherical confinement, a narrow aperture and alignment with the wall are sufficient to generate a transient condensate whose evaporation regulates the supply of escaping cells. The sporangium may therefore be more than a container from which individual zoospores search for an exit: collective interactions could turn it into a dynamic reservoir that controls the release of infective cells.

Interestingly, the wall-alignment strength that best reproduces the experimental kinetics ($K_W/\epsilon_0=250$) is close to the value that produces the fastest emptying in the model. The initial escape rate is maximal around $K_W/\epsilon_0\approx175$, while the total emptying time is shortest at $K_W/\epsilon_0=250$ (Fig.~\ref{fig:InteractionsTorque}B,C). Thus, the orientation of zoospores relative to the inner sporangium surface may be close to optimal for release. Although the precise optimum remains to be established, and wall alignment is only an effective description of cell--wall interactions, this possibility suggests that zoospore orientation could influence the time cells spend confined and, ultimately, their opportunities to encounter new hosts during a bloom ~\cite{alacid2015new}. Testing this hypothesis will require measuring zoospore orientation near the wall, for example in sporangia containing few cells, and comparing release dynamics across conditions or strains with altered motility.

\subsection{Perspectives and conclusion}

With only repulsive self-propelled ellipsoids and two effective wall interactions, the model captures the main features of zoospore release: the emptying curves, inter-escape intervals and escape-speed distributions. Neither attraction, signalling nor built-in heterogeneity between cells is required; the two motility populations and their sequential release emerge from the collective dynamics alone. To our knowledge, this provides the first description of collective narrow escape in three-dimensional confinement grounded in a biological system. The proposed mechanism of condensate evaporation can therefore be tested in other confined active systems.

The model also suggests several directions for further work. Resolving flagellar dynamics and hydrodynamic interactions, and allowing cell-to-cell variability in swimming speed, would establish how far the condensate mechanism extends beyond steric interactions and may help account for the higher absolute escape speeds measured experimentally (approximately twice those in the simulations). The effective wall-alignment torque and aperture drag could likewise be constrained through direct measurements. Other parameters held fixed here offer additional routes to test the model's predictions. Varying the initial density would establish the conditions under which the condensate forms; at sufficiently low density, particles should escape independently, with exponential kinetics. Varying activity, for example through the Péclet number, could reveal whether escape is optimized at an intermediate activity. Changing the aperture size or number of exits would help distinguish aperture-limited from supply-limited escape, while varying chamber radius would reveal how curvature affects condensate formation and evaporation ~\cite{iyer2023dynamics}.

Although the proposed condensate cannot currently be resolved directly by bright-field microscopy, the observed escape dynamics provide indirect experimental support for the mechanism. Three-dimensional imaging of the sporangium interior, for example by confocal or light-sheet microscopy, could provide further insight into the organization and dynamics of zoospores within the chamber, and offer a more direct test of the proposed condensate picture.

In summary, escape from confinement in active systems need not be controlled by the dynamics of individual swimmers at the aperture. It can instead be regulated by collective organization within the confined population. Cell--cell interactions generate a dense phase whose evaporation continuously supplies a freely swimming population, producing non-exponential escape until the reservoir is depleted and independent escape takes over. Whether collective organization accelerates or hinders release depends on its coupling to the boundary. Confinement is therefore not simply a passive container, but an active participant in collective transport.

\section{Methods}

\subsection{Experimental methods}
\subsubsection{Host and parasitoid cultures and infection}

Experiments were conducted using a single strain of the dinoflagellate host \textit{Alexandrium minutum} and the parasitoid \textit{Parvilucifera sinerae}, both kindly provided by Esther Garcés' laboratory. Non-axenic host cultures were maintained in L1 medium \cite{guillard1995culture} at $20\pm1\,^{\circ}\mathrm{C}$, under an irradiance of $100\,\mu$mol photons m$^{-2}$ s$^{-1}$ and a 12:12 h light:dark photoperiod.

Parasitoid cultures were propagated by transferring aliquots of mature sporangia (1 mL) every 5--7 days into uninfected host cultures of \textit{A. minutum}, maintained in sterile polystyrene Petri dishes. Following infection, sporangia were kept at $4\,^{\circ}\mathrm{C}$ in the dark to promote synchronous maturation. After 12--15 days, infected cells had reached the mature sporangium stage, characterized by chambers completely filled with dormant zoospores and the absence of remaining host cells. Sporangia were used for experiments within this maturation period to ensure consistency in their developmental stage. One day before each experiment, mature sporangia were transferred from $4\,^{\circ}\mathrm{C}$ to fresh medium and maintained at $20\pm1\,^{\circ}\mathrm{C}$ under light.

\subsubsection{Preparation of experimental chambers and sporangia activation}

Zoospore release was induced by exposure to cell-free exudates from exponentially growing \textit{A. minutum} cultures, following the chemical-signalling protocol described by Garcés et al in ~\cite{garces2013host}. Exudates were prepared immediately before each experiment by filtering 10 mL of host culture through 0.22-$\mu$m pore-size Swinnex filters (Millipore). Experimental mixtures were prepared in 2-mL phytoplankton chambers by combining 0.5 mL of mature \textit{P. sinerae} sporangial suspension, previously equilibrated at $20\,^{\circ}\mathrm{C}$, with 1.5 mL of the filtered host-culture exudates. The resulting exposure to host-derived chemical cues induced the activation of mature sporangia and the release of infective zoospores.

\subsubsection{Video acquisition} 

Zoospore release was imaged using an inverted Zeiss Axiovert A1 microscope equipped with a $40\times$ objective (NA = 0.6), a custom made dark-field stop and a Pike-505 camera (Allied Vision Technologies). Videos were acquired at 15 frames s$^{-1}$. A total of 15 independent videos of zoospore release were recorded and analyzed.

\subsubsection{Negative staining and transmission electron microscopy (TEM)}

Zoospores were obtained from a mature \textit{P. sinerae} culture grown for six days in a 24-well plate, and their release was promoted by gently pipetting the culture.  After \SI{30}{\minute}, the supernatant containing the released zoospores was collected and fixed with \SI{0.2}{\micro\meter}-filtered glutaraldehyde to a final concentration of 2\%. Cells were pelleted by centrifugation ($600\times g$, \SI{5}{\minute}) and resuspended in \SI{80}{\micro\litre} of supernatant.

A \SI{3.5}{\micro\litre} drop of the concentrated suspension was applied to a glow-discharged, carbon-coated 200-mesh copper grid and left to adsorb for \SI{2}{\minute}. Excess liquid was removed by blotting from the side with filter paper. The grid was then washed with three successive drops of ultrapure water. Samples were negatively stained with \SI{3.5}{\micro\litre} of 2\% (w/v) aqueous uranyl acetate for \SI{20}{\second}, blotted and air-dried. Grids were imaged in transmission (TEM) and scanning transmission (STEM) modes on a Talos F200i (S)TEM (Thermo Fisher Scientific) electron microscope operated at \SI{80}{\kilo\volt} at the Scientific-Technical Services of the University of the Balearic Islands (UIB).

\subsubsection{Scanning electron microscopy (SEM)}

Sporangia were obtained from a mature \textit{P.~sinerae} culture grown in L1 medium in a 24-well plate during 4 days, and zoospore release was promoted by gently pipetting. After 20--\SI{30}{\minute}, samples were collected and fixed with filtered glutaraldehyde (2\% final concentration) for \SI{30}{\minute}. Aliquots (0.5--\SI{4}{\milli\litre}) were filtered onto poly-L-lysine-coated polycarbonate filters (\SI{10}{\micro\meter} pore size) and, without drying, rinsed successively with \SI{5}{\milli\litre} of artificial seawater, 1:1 artificial seawater:ultrapure water and ultrapure water. Samples were then dehydrated in a graded ethanol series (15, 30, 50, 70, 80, 90, 95 (twice) and 100\%; \SI{10}{\minute} each), dried with hexamethyldisilazane (HMDS) for 10--\SI{15}{\minute}, air-dried and sputter-coated with gold. Samples were imaged with secondary electrons on a Hitachi S-3400N scanning electron microscope operated at \SI{15}{\kilo\volt} at the Scientific-Technical Services of the University of the Balearic Islands (UIB). For display, the background of the SEM image was removed by segmenting the sporangium and associated host material.
\subsubsection{Trajectory detection and escape identification}

Parasite trajectories were extracted using a custom tracking pipeline implemented in MATLAB (MathWorks). 
For each video, the sporangium was manually delineated in the first frame to generate a binary mask, from which three concentric boundaries (B1–B3) were defined by morphological dilation to divide the surrounding space into two annular regions: Regions A and B (see Supplementary Video 2).

Individual opercula could not be reliably identified in bright-field microscopy because the spherical geometry of the sporangium frequently placed them outside the focal plane or on its far side. Consequently, escape events were detected within annular regions surrounding the segmented sporangium rather than being assigned to individual opercula. Because parasites accumulated near the sporangium following release, newly emerged parasites rapidly mixed with previously escaped individuals, making particle overlap and trajectory crossings common. Escape events were therefore identified using a region-of-origin tracking strategy rather than by simple detection within the annulus.

Boundary B1 was positioned immediately outside the sporangium mask to exclude stationary debris and repeated crossings close to the opercula. Boundary B2 defined the outer limit of the escape detection region (Region A), whose thickness was maintained at approximately 8.5 ± 2.4 \textmu m, with minor adjustments to accommodate differences in sporangium size and image regions obscured by debris. Boundary B3 was positioned at a fixed distance of 80 pixels (26.8 \textmu m) from the sporangium surface and defined an outer buffer region (Region B), which preserved trajectory continuity while preventing parasites approaching from the surrounding medium from being classified as newly escaped individuals.

Parasites were detected independently in Regions A and B using a custom MATLAB (MathWorks) image-processing pipeline. Video frames were converted to grayscale and thresholded to generate binary images, and connected components were identified by blob analysis. Blob centroids located between boundaries B1 and B3 were retained as candidate detections. Detected particles were linked across consecutive frames using a nearest-neighbour tracking algorithm. Tracks with a cumulative displacement smaller than 10 pixels were discarded. Each trajectory retained its region of first detection throughout tracking. Escape events were defined as trajectories first detected in Region A, whereas trajectories first detected in Region B were classified as external swimmers and excluded from escape analyses.

Trajectory coordinates were converted from pixels to micrometers using a calibration factor of 0.345~\si{\micro\meter}.pixel$^{-1}$. Instantaneous velocities were calculated from the time derivatives of the trajectory coordinates. Trajectories were analyzed both without smoothing and after Gaussian smoothing using moving windows of 3. Escape speed was defined as the mean velocity over the first three trajectory positions. The time of each escape event was obtained from the frame number of its first detection divided by the acquisition frame rate (15 frames.s$^{-1}$). Inter-event intervals were calculated as the difference between consecutive escape times. 

\subsection{Simulation methods} \label{s:simulations_methods}

\subsubsection{Units}\label{s:units}

Experimental observations \cite{jeon2018revisiting,garces2010ultrastructure} indicate that \textit{Parvilucifera} zoospores can be approximated as ellipsoids, with an estimated major axis of $5.46 \,\mu m \pm 0.83 \,\mu m$ and minor axis of $1.75 \,\mu m \pm 0.21 \,\mu m$. These dimensions yield an experimental aspect ratio of $\kappa_{\mathrm{exp}} \approx 3.12$. Accordingly, we model the zoospores as active ellipsoids with an aspect ratio $\kappa = 3.0$ and circular cross-sections.

We define the length of the minor axis of a zoospore, $\sigma_0 = 1.75 \,\mu m$, the thermal energy, $\epsilon_0 = k_BT = 4.14\times 10^{-21} \,J$ at $T = 300\,K$, and the dynamic viscosity of water, $\eta_0 = 10^{-3}\,kg/(ms)$ at $T \approx 300\,K$, as the fundamental units of the model. The corresponding time scale is therefore $\tau_0 = \eta_0\sigma_0^3/\epsilon_0 \approx 1.2939\,s$, which represents the characteristic time for a microparticle of diameter $\sigma_0$ to diffuse over a distance equal to its diameter. All remaining units are derived from these fundamental scales. Consequently, all simulation quantities are expressed in reduced units based on the selected length, energy and time scales. Table \textbf{S1} summarizes the simulation parameters and their corresponding values in reduced and SI units.

\subsubsection{Diffusion tensors}\label{section:diffusion_tensors}

The zoospores are modelled as prolate ellipsoids with semiaxes $a = 3.0\sigma_0$ and $b = c = \sigma_0$, oriented along the $x$, $y$ and $z$ directions, respectively. This geometry yields an aspect ratio $\kappa = 3.0$, consistent with the experimental estimate ($\kappa_{\mathrm{exp}} \approx 3.12$). Owing to their anisotropic shape, the translational and rotational friction coefficients, $\bm{\gamma}_T$ and $\bm{\gamma}_R$, depend on the direction of motion and are therefore described by tensors. We assume that both tensors are diagonal, such that all off-diagonal components vanish. For prolate ellipsoids, the inverse aspect ratio is $p = 1/\kappa < 1$, and the corresponding components of the friction tensors are given by \cite{hoffmann20093d}

\begin{equation}
G(p) = \frac{\ln\left(\frac{1 + \sqrt{1 - p^2}}{p}\right)}{\sqrt{1 - p^2}}
\end{equation}

\begin{equation}
\gamma_{T,x} = \frac{8 \pi \eta R_x (1 - p^2)}{(2 - p^2) G(p) - 1}
\end{equation}

\begin{equation}
\gamma_{T,y} = \gamma_{T,z} = \frac{16 \pi \eta R_x (1 - p^2)}{(2 - 3p^2) G(p) + 1}
\end{equation}

\begin{equation}
\gamma_{R,x} = \frac{16 \pi \eta R_x^3 p^2 (1 - p^2)}{3\left(1 - p^2 G(p)\right)}
\end{equation}

\begin{equation}
\gamma_{R,y}=\gamma_{R,z} = \frac{16 \pi \eta R_{x}^3 (1 - p^4)}{3\left((2 - p^2) G(p) - 1\right)}
\end{equation}

The translational and rotational diffusion tensors are subsequently obtained from the Stokes--Einstein relations,

\begin{equation}
\bm{D}_T = \frac{k_B T}{\bm{\gamma}_T}
\end{equation}

\begin{equation}
\bm{D}_R = \frac{k_B T}{\bm{\gamma}_R}.
\end{equation}

Here, the dynamic viscosity of the medium is $\eta = 1.0$ in reduced units, and $R_x = a/2$, $R_y = b/2$ and $R_z = c/2$. These expressions have been widely employed to describe the Brownian motion of passive and active ellipsoids \cite{hoffmann20093d,han2006brownian,koenig1975brownian,broker2024collective}.

\subsubsection{Equations of motion}\label{s:equations_motion}

The translational and rotational dynamics of the active ellipsoids are governed by

\begin{equation}
    \frac{d \bm{r}_i}{dt} = \frac{\bm{D}_T}{k_BT}\left[F_A\hat{\bm{u}}_i - \bm{\nabla}_{\bm{r}_i}U^{GB}_{WCA}(\{\bm{r}_j,\hat{\bm{u}}_j\}) + \mathbf F_i^{\mathrm{drag}} \right ] + \bm{\xi}^T_i
\end{equation}

\begin{equation}
    \frac{d\hat{\bm{u}}_i}{dt} = \frac{\bm{D}_R}{k_BT}\left[ \bm{\Gamma_W} - \bm{\nabla}_{\bm{\theta}_i}U^{GB}_{WCA}(\{\bm{r}_j,\hat{\bm{u}}_j\}) \right] + \bm{\xi}^R_i.
\end{equation}

Here, $\bm{r}_i$ and $\hat{\bm{u}}_i$ denote the position and unit orientation vectors of ellipsoid $i$, respectively, with $\hat{\bm{u}}_i$ directed along its major axis. The parameter $F_A$ is the magnitude of the self-propulsion force, while $U^{GB}_{WCA}$ describes the interparticle interaction potential. The additional force $\mathbf F_i^{\mathrm{drag}}$ accounts for localized friction at the operculum, whereas $\bm{\Gamma}_W$ represents a restoring torque that aligns active ellipsoids with the chamber wall when they approach it. Both contributions are described in detail below.

The ellipsoids undergo anisotropic translational and rotational Brownian motion. Translational thermal fluctuations are introduced through random forces with zero mean and correlations given by

\begin{equation}
\langle \bm{\xi}^T_i(t)\otimes\bm{\xi}_j^T(t')\rangle = 2\bm{D}_{T}\delta_{ij} \delta(t-t').
\end{equation}

Similarly, rotational thermal fluctuations are introduced through random torques with zero mean and correlations

\begin{equation}
\langle \bm{\xi}^R_i(t)\otimes\bm{\xi}_j^R(t')\rangle = 2\bm{D}_{R}\delta_{ij} \delta(t-t').
\end{equation}

\subsubsection{Interactions between active ellipsoids (cell--cell)}\label{s:interactionsGB}

Interparticle interactions are described by a purely repulsive Gay--Berne potential, which provides an analogue of the Weeks--Chandler--Andersen (WCA) potential for ellipsoidal particles. For simplicity, we neglect energetic anisotropy by setting the energy parameters (depth of the potential well) for end-to-end and side-to-side configurations equal, $\epsilon_{\mathrm{side}} = \epsilon_{\mathrm{end}} = \epsilon_0$.

The resulting potential is defined as

\begin{equation}
U^{\mathrm{GB}}_{WCA}(\mathbf{r}_{ij}, \hat{\mathbf{u}}_i, \hat{\mathbf{u}}_j)
=
\begin{cases}
U_{\mathrm{rep}}(\mathbf{r}_{ij}, \hat{\mathbf{u}}_i, \hat{\mathbf{u}}_j), & r_{ij} < r_c \\
0, & r_{ij} \ge r_c
\end{cases}
\end{equation}

where $r_c = \sigma_0(2^{1/6} - 1) + \sigma$, and

\begin{equation}
\begin{aligned}
U_{\mathrm{rep}}
=&\,
4 \epsilon(\hat{\mathbf{u}}_i,\hat{\mathbf{u}}_j)
\Bigg[
\left(
\frac{\sigma_0}{r_{ij}-\sigma+\sigma_0}
\right)^{12}
-
\left(
\frac{\sigma_0}{r_{ij}-\sigma+\sigma_0}
\right)^{6}
\Bigg] \\
&\,
+ \epsilon(\hat{\mathbf{u}}_i,\hat{\mathbf{u}}_j),
\end{aligned}
\end{equation}

with $\mathbf{r}_{ij} = \mathbf{r}_i - \mathbf{r}_j$,
$r_{ij} = |\mathbf{r}_{ij}|$, and
$\hat{\mathbf{r}}_{ij} = \mathbf{r}_{ij}/r_{ij}$. The orientation-dependent energy parameter is

\begin{equation}
\epsilon =
\epsilon_0
\left[
1 - \chi^2
(\hat{\mathbf{u}}_i \cdot \hat{\mathbf{u}}_j)^2
\right]^{-1/2},
\end{equation}

where $\chi$ is the shape anisotropy parameter, defined as

\begin{equation}
\chi = \frac{\kappa^2 - 1}{\kappa^2 + 1}.
\end{equation}

The effective contact distance between two ellipsoids depends on their relative positions and orientations and is given by

\begin{equation}
\begin{aligned}
\sigma
=&\,
\sigma_0
\Bigg[
1
-\frac{\chi}{2}
\Bigg(
\frac{
\left(
\hat{\mathbf{r}}_{ij}\cdot\hat{\mathbf{u}}_i
+
\hat{\mathbf{r}}_{ij}\cdot\hat{\mathbf{u}}_j
\right)^2
}{
1+\chi
\left(
\hat{\mathbf{u}}_i\cdot\hat{\mathbf{u}}_j
\right)
}
\\
&\qquad\qquad
+
\frac{
\left(
\hat{\mathbf{r}}_{ij}\cdot\hat{\mathbf{u}}_i
-
\hat{\mathbf{r}}_{ij}\cdot\hat{\mathbf{u}}_j
\right)^2
}{
1-\chi
\left(
\hat{\mathbf{u}}_i\cdot\hat{\mathbf{u}}_j
\right)
}
\Bigg)
\Bigg]^{-1/2}.
\end{aligned}
\end{equation}

This expression is an approximation to the minimum distance between two ellipsoids rather than an exact geometrical solution. The exact distance expression was introduced less than 20 years ago \cite{zheng2007distance} and is exact only for two-dimensional ellipsoids. We employ the LAMMPS implementation of the potential described in \cite{broker2024collective}, which is a modification of the original Gay--Berne potential widely used in liquid-crystal simulations \cite{brown2009liquid}.

\subsubsection{Structure of the sporangium}\label{s:sporangium}

The spherical chamber representing the sporangium is modelled as a discrete shell of particles distributed quasi-uniformly over the surface of a sphere centred at $\bm{r}_c = [c_x,c_y,c_z]$, with radius $R_{\mathrm{S}}=6.75\sigma_0$, consistent with the experimental value. The simulation box is cubic, with side lengths $L_x=L_y=L_z=2R_{\mathrm{S}}+2\sigma_{\mathrm{W}}$. This choice ensures that the chamber is fully contained within the computational domain while allowing escape events to be detected. Here, $\sigma_{\mathrm{W}}=\sigma_0$ denotes the diameter of the spherical particles forming the chamber wall. The wall particles do not interact with one another and interact only with the active ellipsoids inside the chamber.

The wall comprises approximately $N_{\mathrm{W}}\approx4\pi R_{\mathrm{S}}^2/l_{\mathrm{W}}^2$ particles, where $l_{\mathrm{W}} = 0.5\sigma_0$ is the target lattice spacing on the spherical surface. Their positions are generated using a Fibonacci lattice, which provides a quasi-uniform distribution of points over the sphere. For particle indices $i=0,\ldots,N_{\mathrm{W}}-1$, the coordinates are given by

\begin{equation}
\mathbf{r}_i
=
R_{\mathrm{S}}
\left(
\sqrt{1-z_i^2}\cos\theta'_i,\;
\sqrt{1-z_i^2}\sin\theta'_i,\;
z_i
\right),
\end{equation}

where $z_i=1-2i/(N_{\mathrm{W}}-1)$ and $\theta'_i=2\pi i/\varphi$, with $\varphi=(1+\sqrt{5})/2$ denoting the golden ratio.

A circular aperture (operculum) is then introduced by randomly selecting its centre on the spherical surface. The aperture has a radius $R_{\mathrm{O}}\approx(b + \sigma_{\mathrm{W}})/2$, allowing only one zoospore to escape at a time. It is created by removing all wall particles whose centres lie within the aperture radius. The active ellipsoids interact with the wall particles through the same repulsive Gay--Berne potential used for cell--cell interactions, with the interaction geometry corresponding to that between a sphere (wall particle) and an ellipsoid (cell).

\subsubsection{Aligning torque with respect to the wall normal (cell--wall)}\label{s:torque}

To account for the tendency of active ellipsoids to align with the chamber wall, we introduce a restoring torque that aligns their self-propulsion direction, $\hat{\bm{u}}_i$, with the local wall normal, $\hat{\bm{n}}_i$, when they approach the boundary. The torque is defined as

\begin{equation}
\bm{\Gamma_{\mathrm{W}}} =
\begin{cases}
0, &  |\bm{r}_i - \bm{r}_c|<R_{\mathrm{W}}\\
K_W \bm{\hat{u}}_i\times \bm{\hat{n}}_i, & |\bm{r}_i - \bm{r}_c|\geq R_{\mathrm{W}},
\end{cases}
\end{equation}

where $R_{\mathrm{W}} = R_{\mathrm{S}} -\sigma_{\mathrm{W}}/2 - a$ defines the distance from the chamber centre beyond which the aligning torque is activated, and $K_{\mathrm{W}}$ is the wall-alignment strength. This restoring torque was implemented in LAMMPS using an in-house modification.

\subsubsection{Localized friction at the operculum}\label{s:localizedfriction}

To account for the additional resistance experienced by zoospores during escape, we introduce a phenomenological drag force that acts locally within a spherical region centered at the aperture position, $\mathbf r_O=(x_O,y_O,z_O)$, and directed along the radial direction. The force is defined as

\begin{equation}
\mathbf F_i^{\mathrm{drag}}
=
-F_{\mathrm{drag}}\,
\chi_h(\mathbf r_i)\,
\hat{\mathbf n}_i.
\label{eq:local_escape_drag}
\end{equation}

The spatial dependence of this force is controlled by the indicator function

\begin{equation}
\chi_h(\mathbf r_i)
=
\begin{cases}
1, & |\mathbf r_i-\mathbf r_O| < R_D,\\
0, & |\mathbf r_i-\mathbf r_O| \geq R_D,
\end{cases}
\end{equation}

where $R_D = \sigma_0$ is the radius of the region in which the additional escape resistance is active.

This contribution does not represent a change in the viscosity of the surrounding thermal bath. Rather, it is introduced phenomenologically to account for additional resistance near the operculum, potentially arising from unresolved steric interactions, hydrodynamic hindrance or a smaller effective aperture size. Its inclusion is motivated by experimental observations of the escape process.

\subsubsection{Simulations details}\label{s:simulation_details}

Ellipsoids are initially placed inside the spherical chamber on an orthorhombic lattice centered at the chamber origin. Each particle has semi-axes $(a/2,b/2,c/2)$, and the lattice spacing is chosen as $\Delta x=0.8a$, $\Delta y=0.8b$, and $\Delta z=0.8c$. Although this initialization introduces particle overlaps, these are removed during a short minimization run.

Candidate lattice positions are generated throughout the simulation box, and only those satisfying
\begin{equation}
\left|\mathbf{r}-\mathbf{r}_c\right|
+\frac{1}{2}\max(a,b,c)
\leq
R_{\mathrm{S}}
\end{equation}
are retained, ensuring that every ellipsoid is initially fully contained within the spherical chamber. Particle orientations are assigned randomly between the two opposite directions along the $z$ axis, and particles are added until the desired volume fraction is reached.

To remove any residual spatial ordering introduced by the lattice initialization, the resulting configuration is equilibrated by performing a passive Brownian dynamics simulation at high temperature ($T=10k_{\mathrm{B}}/\epsilon_0$) for $10^6$ time steps using a time step $dt=10^{-5}\tau_0$. This procedure produces a fully randomized distribution of particle positions and orientations. Before the production run, the system evolves in the $NVT$ ensemble for $10^4$ time steps to thermalize the system at the temperature $T = k_B/\epsilon_0$. Finally, after thermalization, we add the self-propulsion force to each particle to then leave evolve the system following Brownian Dynamics until the sporangium is emptied.

\subsubsection{Clustering analysis}\label{s:clustering}

Clusters were identified using the cluster analysis algorithm implemented in OVITO \cite{stukowski2010visualization}. Particles separated by less than a prescribed cutoff distance, ($r_{\mathrm{cl}} = 1.1\sigma_0$), were considered connected, and connected particles were assigned to the same cluster. We identify the largest cluster within the system, corresponding to the MIPS-like condensate, and its size, $n_{lc}$, is used to characterize its decay in time.

\subsubsection{Lambert azimuthal projection and density maps}\label{s:Lambert}

The spatial distribution of the particles belonging to the largest cluster was
mapped onto the surface of the spherical sporangium. The reference frame was
translated and rotated such that the axis normal to the tangent plane at the
operculum defines the local $z$-axis. For each particle at position
$\mathbf{r}_i$, its radial projection onto the spherical surface was obtained as
\begin{equation}
\mathbf{r}_i^{\,s}
=
R_{\mathrm{S}}\,
\frac{\mathbf{r}_i-\mathbf{r}_c}
{|\mathbf{r}_i-\mathbf{r}_c|},
\end{equation}
where $\mathbf{r}_c$ is the centre of the sporangium and $R_{\mathrm{S}}$ its
radius. The resulting spherical coordinates $(\theta^L_i,\phi^L_i)$, measured
relative to the operculum, were mapped onto a two-dimensional disk using the
Lambert azimuthal equal-area projection,
\begin{equation}
\rho^L_i=2R_{\mathrm{S}}\sin\left(\frac{\theta^{L}_i}{2}\right),
\qquad
x^L_i=\rho^L_i\cos\phi^L_i,\quad
y^L_i=\rho^L_i\sin\phi^L_i .
\end{equation}

The projected particle positions were binned on a regular Cartesian grid. The
local surface density was calculated as
\begin{equation}
\rho(x,y)=\frac{N(x,y)}{\Delta x\,\Delta y},
\end{equation}
where $N(x,y)$ is the number of particles in each bin and
$\Delta x\,\Delta y$ is the bin area. The resulting density field was smoothed
with a Gaussian filter with standard deviation $\sigma_{\mathrm{G}}=2$ bins.
The same binning and density scale were used for all frames to allow direct
comparison of the density maps. To smooth the time fluctuations of the density maps, moving averages in windows of 10 frames are used.

\subsubsection{Advective and emptying time scales}\label{s:Tau}

\paragraph{Advective time (Fig.~\ref{fig:ExperimentalResults2}A,B).}
To compare escape kinetics between experiments and simulations, time is expressed in units of the time a swimmer needs to travel its own body length. For the simulations, $\tau = t\,v_a/\ell_{\mathrm{sim}}$, where $v_a = 55.53~\mu$m\,s$^{-1}$ is the self-propulsion speed. For the experiments, $\tau$ instead accumulates the inter-escape intervals weighted by the measured escape speeds, $\tau_j = \sum_{i\le j} \frac{v_i\,\Delta t_i}{\ell_{\mathrm{exp}}}$
Each system is rescaled by its own body length. For the experiments we use the measured long axis of the zoospores, $\ell_{\mathrm{exp}} = 5.46~\mu$m.
For the simulations we use the long axis of the model ellipsoid, $\ell_{\mathrm{sim}} = \kappa\sigma_0 = 3\times1.75~\mu\mathrm{m} = 5.25~\mu$m. This is the length that actually sets the steric interactions, packing and escape geometry in the model.
The two lengths differ by about 4\%, a difference that comes only from rounding the experimental aspect ratio ($\kappa_{\mathrm{exp}}\approx3.12$) to $\kappa = 3$ in the model. With this choice, $\tau$ counts body lengths traveled in both systems, and $\Delta\tau = 1$ corresponds to the time needed to swim one body length.

\paragraph{Emptying-scaled time (Fig.~\ref{fig:MIPS-Dynamics}C).}\label{s:commonaxis}
To compare condensate dissolution in the simulations with the experimental escape kinetics, $\tau$ is further divided by the intrinsic emptying scale of each system, $\tau_{\mathrm{lin}}=1/|m|$, where $m$ is the slope of the linear regime of the linear-exponential fit to $N/N_{\max}(\tau)$ (Supplementary Section~S3,S4). Each experimental sporangium $k$ is rescaled by its own fit, $\tau_j/\tau_{\mathrm{lin},k}$, and the simulations by the fit to their mean, $\tau/\tau_{\mathrm{lin,sim}}$. Because $\tau_{\mathrm{sim}}$ and $\tau_{\mathrm{lin,sim}}$ are measured on the same axis, $v_a$ and $\ell_{\mathrm{sim}}$ cancel, so that $\tau/\tau_{\mathrm{lin,sim}}=t/T_{\mathrm{lin}}$, with $T_{\mathrm{lin}}$ the linear-regime emptying time in seconds. $\tau/\tau_{\mathrm{lin}}=1$ corresponds to the time at which a sporangium would be empty if it kept its initial escape rate. The simulated condensate curve, recorded as a function of $t/t_{\max}$, is converted using the mean simulation duration.




\section{Data availability}

The main data used in this study are available in the Zenodo database with doi: 10.5281/zenodo.24978687

\section{Code availability}

The codes used in this study are available in the Zenodo database with doi: 10.5281/zenodo.24978687

\section*{Acknowledgements}

The authors thank Toni Busquets, Optic and Electron Microscopy Service, Serveis Cientificotècnics (SCT) of the University of the Balearic Islands (UIB) for access to instrumentation and technical support. We thank Mary Kane (IMEDEA, UIB-CSIC) for maintaining the \textit{A. minutum} and \textit{P. sinerae} cultures, and Mariona Segura-Noguera (IMEDEA, UIB-CSIC) for her help with sample preparation and scanning electron microscopy imaging. H. S. acknowledges the insightful discussions with Dr. José Martín Roca on the LAMMPS implementation of the active torque developed for this study. Funding from PID2023-146578NB-I00 grant from the Spanish Ministerio de Ciencia e Innovación (MICINN), the Agencia Estatal de Investigación (AEI) and grant RGP007/2024 from the International Human Frontier Science Program Organization with the award (https://doi.org/10.52044/HFSP.RGP0072024.pc.gr.194152) is acknowledged. The present research was carried out within the framework of the activities of the Spanish Government through the “María de Maeztu Center of Excellence” accreditation to IMEDEA (CSIC-UIB) (CEX2021-001198-M).

\section*{Author contributions}

I.T. and M.P. conceptualized the study. H.S. and L.S.A. contributed to the conceptual framework. I.T. designed and performed the experiments. L.S.A. analyzed the data. H.S. designed and performed the numerical simulations. H.S. and L.S.A. designed and generated the figures and wrote the original draft. All authors interpreted the results and contributed to manuscript revision and discussion.

\section*{Competing interests}

The authors declare no competing interests.

\section*{Supplementary information}

Supplementary information accompanies this paper as a separate document. Additionally, we provide supplementary videos. \textbf{Supplementary Video 1:} contains an experimental video showing the escape of \textit{P. sinerae} from an spherical sporangium. \textbf{Supplementary Video 2:} contains an experimental video with superimposed tracked trajectories of the parasites and the tracking regions and boundaries. Red tracks: cells that re-entered Region A after visiting Region B; white tracks: all other tracked cells. The video illustrates the tracking procedure; escape events are defined in Methods 4.1.6. \textbf{Supplementary Video 3:} contains a video of the simulated system of active ellipsoids escaping from the spherical chamber. Time is displayed in arbitrary simulation time units. To convert it to seconds, it has to be multiplied by the conversion factor $1000\tau_0dt$, with $dt = 1\times10^{-5}$ and $\tau_0 = 1.2939 s$. \textbf{Supplementary Video 4:} contains the evolution of the active ellipsoids belonging to MIPS-like condensate observed from an orthogonal view with the operculum located at the center for $\phi_0 = 0.4$, $K_W/\epsilon_0 = 250$ and $F_{\mathrm{drag}}\sigma_0/\epsilon_0 = 50$. \textbf{Supplementary Video 5:} contains a video of the 2D-projected local density's evolution in the operculum frame as described in Section \ref{s:Lambert}. Time is displayed in seconds and trajectories from Supplementary Video 4 were used to calculate the local density map. \textbf{Supplementary Video 6:} contains the evolution of an emergent flocking state for $\phi_0 = 0.4$, $K_W/\epsilon_0 = 0$ and $F_{\mathrm{drag}}\sigma_0/\epsilon_0 = 50$. \textbf{Supplementary Video 7:} contains an arbitrary orthogonal view  simulated trajectory for non-interacting particles ( $K_W/\epsilon_0 = 250$ and $F_{\mathrm{drag}}\sigma_0/\epsilon_0 = 50$), displaying the pinning effect induced by the aligning torque that prevails in the absence of inter-particle collisions.


\bibliography{sn}
\bibliographystyle{ieeetr}




\end{document}



{\centering
\sffamily
{\LARGE\bfseries \papertitle\par}
\vspace{1.0em}

{\large
Ludivine Sanchez Arias\textsuperscript{1,$\dagger$},
Horacio Serna\textsuperscript{1,2,$\dagger$},
Marco Polin\textsuperscript{1},
Idan Tuval\textsuperscript{1,*}
\par}
\vspace{0.8em}

{\small
\textsuperscript{1} Mediterranean Institute for Advanced Studies (UIB-CSIC), Carrer Miquel Marques 21, Esporles, E-07190, Spain.\\
\textsuperscript{2} Department of Physics, University of the Balearic Islands, Palma 07122, Balearic Islands, Spain.\\
\textsuperscript{$\dagger$} These authors contributed equally to this work.\\
\textsuperscript{*}Corresponding author: \href{mailto:\corremail}{ituval@imedea.uib-csic.es}
\par}
}

\vspace{1.2em}
\hrule
\vspace{1.2em}


\section{Equivalence between real and LJ units for the parameters that better represent the experimental data}

\begin{table}[htbp]
\centering
\caption{Reduced units system.}
\label{tab:units}
\resizebox{\textwidth}{!}{%
\begin{tabular}{lcc}
\hline
Quantity & Real value (SI) & Reduced value (LJ) \\
\hline

Length scale $\sigma_0$
& $1.75\times10^{-6}\ \mathrm{m}$ & $1$ \\

Energy scale $\epsilon_0=k_B T$ ($T=300\,\mathrm{K}$)
& $4.14\times10^{-21}\ \mathrm{J}$ & $1$ \\

Viscosity $\eta_0$
& $1.0\times10^{-3}\ \mathrm{kg/(m\,s)}$ & $1$ \\

Time scale $\tau_0=\eta_0\sigma_0^3/\epsilon_0$
& $\sim1.2939\ \mathrm{s}$ & $1$ \\

Mass scale $m_0=\eta_0^2\sigma_0^4/\epsilon_0$
(not relevant in BD)
& $\sim2.26\times10^{-9}\ \mathrm{kg}$ & $1$ \\

Translational friction coefficients $\boldsymbol{\gamma}_T$
& $[2.32,\,2.85,\,2.85]\times10^{-8}\ \mathrm{kg/s}$
& $[13.24,\,16.28,\,16.28]$ \\

Rotational friction coefficients $\boldsymbol{\gamma}_R$
& $[0.038,\,0.12,\,0.12]\times10^{-18}\ \mathrm{kg\,m^2/s}$
& $[7.05,\,22.06,\,22.06]$ \\

Translational diffusion coefficients $\mathbf{D}_T$
& $[1.79,\,1.45,\,1.45]\times10^{-13}\ \mathrm{m^2/s}$
& $[0.075,\,0.061,\,0.061]$ \\

Rotational diffusion coefficients $\mathbf{D}_R$
& $[0.11,\,0.03,\,0.03]\ \mathrm{rad^2/s}$
& $[0.1419,\,0.0453,\,0.0453]$ \\

\hline

Self-propulsion speed $v_a$
& $55.53\ \mathrm{\mu m/s}$ & $41.06$ \\

Self-propulsion force $F_a$
& $1.29\times10^{-12}\ \mathrm{N}$ & $543.5$ \\
Drag force at the operculum $F_{\mathrm{drag}}$
& $1.18\times10^{-13}\ \mathrm{N}$ & $50$ \\

Typical wall-aligning torque $K_{\mathrm{w}}$
& $\sim1.03\times10^{-18}\ \mathrm{N\,m}$ & $\sim250$ \\

\hline

Repulsive-GB length parameter $\sigma_0$
& $1.75\times10^{-6}\ \mathrm{m}$ & $1$ \\

Repulsive-GB energy parameter $\epsilon_0$
& $4.14\times10^{-21}\ \mathrm{J}$ & $1$ \\

\hline

Diameter of the sporangium $2R_{\mathrm{S}}$
& $\sim2.36\times10^{-5}\ \mathrm{m}$ & $\sim13.5$ \\

Diameter of the operculum $2R_{\mathrm{O}}$
& $\sim1.75\times10^{-6}\ \mathrm{m}$ & $\sim1$ \\

\hline
\end{tabular}%
}
\end{table}


\section{Simulations' parameters exploration}

\begin{figure}[htbp]
\centering
\includegraphics[width=0.35\textwidth]{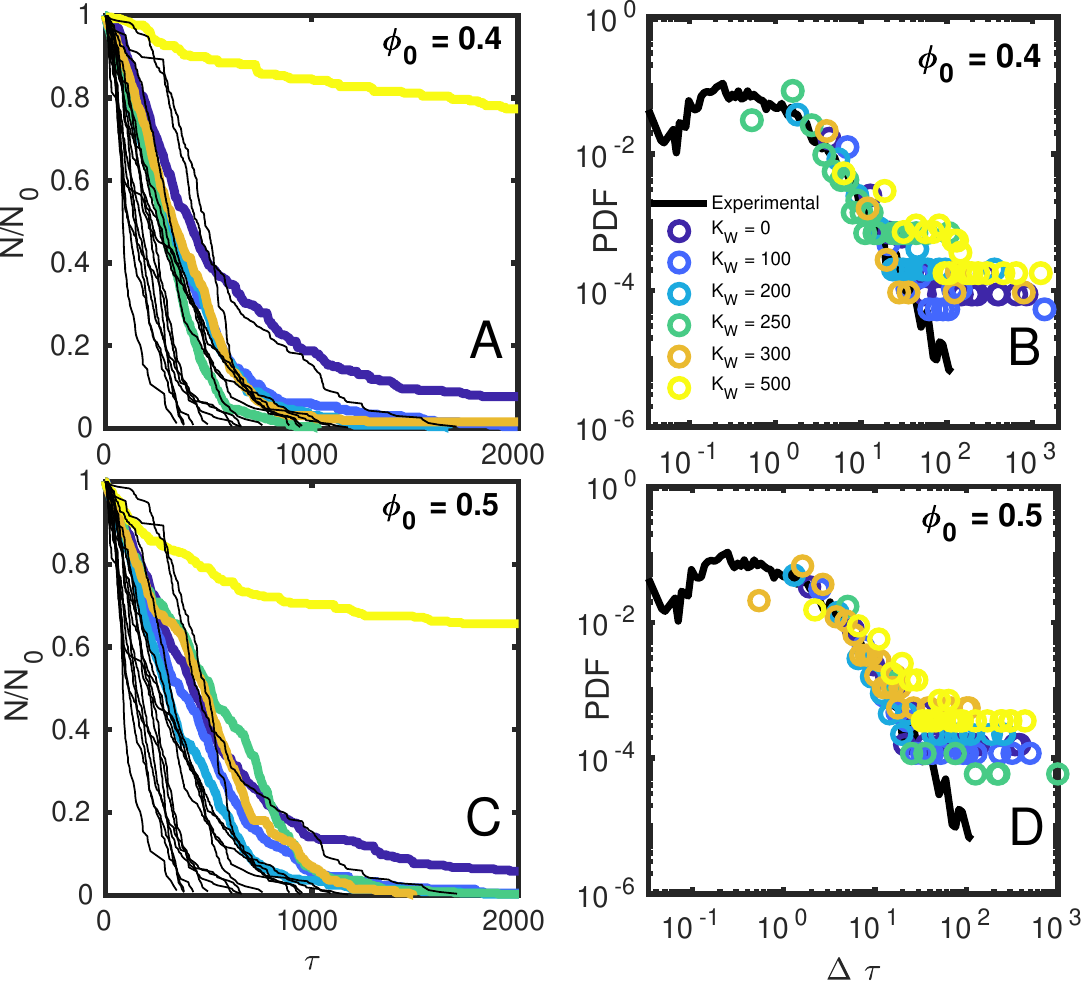}
\caption{Exploration of the model's parameters: the initial volume fraction, $\phi_0$ and the strength of the aligning torque, $K_W/\epsilon_0$, while $F_d \sigma_0/\epsilon_0 = 50$ is kept constant. \textbf{A.} Fraction of particles inside the sporangium as a function of time at $\phi_0 = 0.4$ for different $K_W/\epsilon_0$ \textbf{B.} Inter-escape time intervals PDF at $\phi_0 = 0.4$ for different $K_W/\epsilon_0$ \textbf{C.} Fraction of particles inside the sporangium as a function of time at $\phi_0 = 0.5$ for different $K_W/\epsilon_0$ \textbf{D.} Inter-escape time intervals PDF at $\phi_0 = 0.5$ for different $K_W/\epsilon_0$. The dimensionless time, $\tau = tv_a/\ell_{sim}$ (see Section 4.2.11).}
\label{fig:ParametersExploration}
\end{figure}


\section{Linear + exponential fits of the escape kinetics}

The fraction of particles remaining inside the sporangium, \(N(t)/N_0\), was fitted using a continuous piecewise linear--exponential model,
\[
f(t)=
\begin{cases}
c+mt, & t\leq t_{\mathrm{transition}},\\[4pt]
(c+mt_{\mathrm{transition}})
\exp\!\left[B(t-t_{\mathrm{transition}})\right],
& t>t_{\mathrm{transition}},
\end{cases}
\]
where \(t\) denotes time in seconds, \(c\) and \(m\) are the intercept and slope of the linear regime, \(B<0\) is the exponential decay rate, and \(t_{\mathrm{transition}}\) is the transition time. Continuity at the transition is imposed by construction.

The four parameters were optimized simultaneously by minimizing the sum of squared residuals between the measured and fitted fractions using the Nelder--Mead simplex algorithm (\texttt{fminsearch} in MATLAB). The transition time was constrained to the interval spanned by the data, excluding the endpoints by requiring a minimum number of observations in each fitting regime. This constraint was implemented through a logistic transformation of the optimization variable.

As a reference, a single exponential,
\(f_{\mathrm{exp}}(t)=A\exp(B_{\mathrm{exp}}t)\), was independently fitted to the full dataset by minimizing the sum of squared residuals. The two models were compared using the coefficient of determination,
\[
R^2=1-
\frac{\sum_i [f_i-f_{\mathrm{fit}}(t_i)]^2}
{\sum_i(f_i-\overline{f})^2},
\]
and the model with the higher global \(R^2\) was selected.

\begin{figure}[htbp]
\centering
\includegraphics[width=0.8\textwidth]{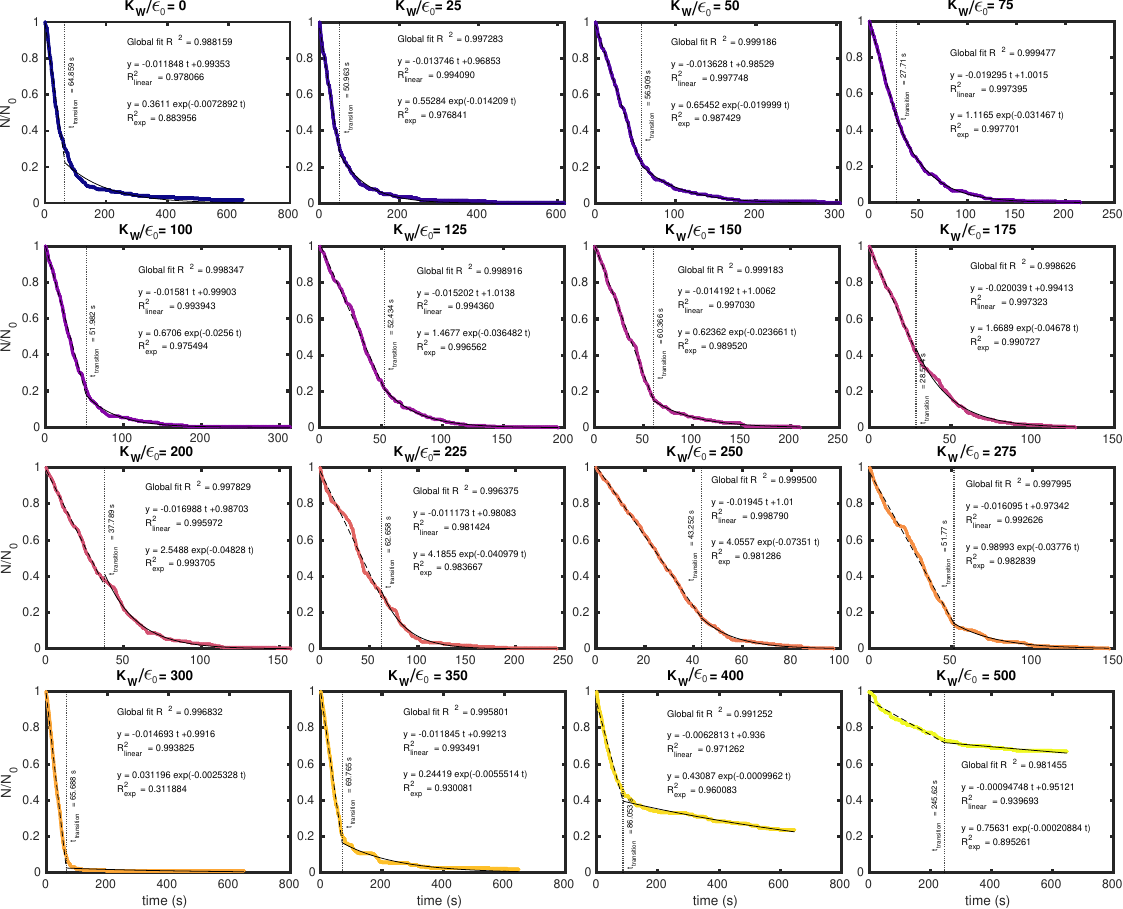}
\caption{Linear--exponential fits of the escape kinetics curves for all the values of $K_{\mathrm{W}}/\epsilon_0$ considered. Note that the case for $K_W/\epsilon_0 = 0$ can be reasonably fit with the linear-exponential model. The slope of the linear regime here is reported in Fig. 5C. However, the fit to an exponential-exponential model reported in the main text is better (global $R^2 = 0.9977$) consistent with the described flocking state.}
\label{fig:Fits}
\end{figure}


\section{Linear + exponential fits of the experimental escape kinetics}
\label{sec:experimental_fits}

The escape kinetics of each experimentally observed sporangium $k$ was analysed with the same piecewise linear--exponential model used for the simulations (Section~S3). In the experiments, however, the fits are done in terms of the advective time rather than the physical time.

For a sporangium releasing a total of $N$ parasites, each escape event $j=1,\dots,N$ is assigned its advective time $\tau_j$ i.e.\ the number of body lengths
swum up to that escape (Section 4.2.11):
\begin{equation}
  \tau_j = \frac{1}{\ell_{\mathrm{exp}}}\sum_{i\le j} v_i\,\Delta t_i ,
  \qquad \ell_{\mathrm{exp}} = 5.46\,\mu\mathrm{m}.
\end{equation}

Immediately after escape $j$, the fraction of parasites remaining inside the sporangium is \begin{equation} \frac{N}{N_{\max}}\bigg|_j = \frac{N-j}{N}. \label{eq:exp_escape_curve} \end{equation}

All detected escapes contribute to this curve, including those for which no escape speed could be measured (e.g.\ simultaneous escapes within the same video frame); these events are excluded only from the escape-speed analysis. The resulting curve was fitted with \begin{equation}
f(\tau)=\begin{cases}
c_k+m_k\tau, & \tau\le\tau_{\mathrm{transition}},\\
(c_k+m_k\tau_{\mathrm{transition}})\,e^{B_k(\tau-\tau_{\mathrm{transition}})}, & \tau>\tau_{\mathrm{transition}},
\end{cases} \label{eq:exp_piecewise_model}
\end{equation} with $m_k<0$ and $B_k<0$. The fit used the same procedure as in Section~S3: Nelder--Mead minimisation of the sum of squared residuals, continuity imposed at the transition, and the transition constrained through a logistic transformation. At least five escape events were required on each side of the transition. The optimisation was initialised with the transition placed at 60\% of the recorded escapes.

\begin{figure}[htbp]
\centering
\includegraphics[width=0.85\textwidth]{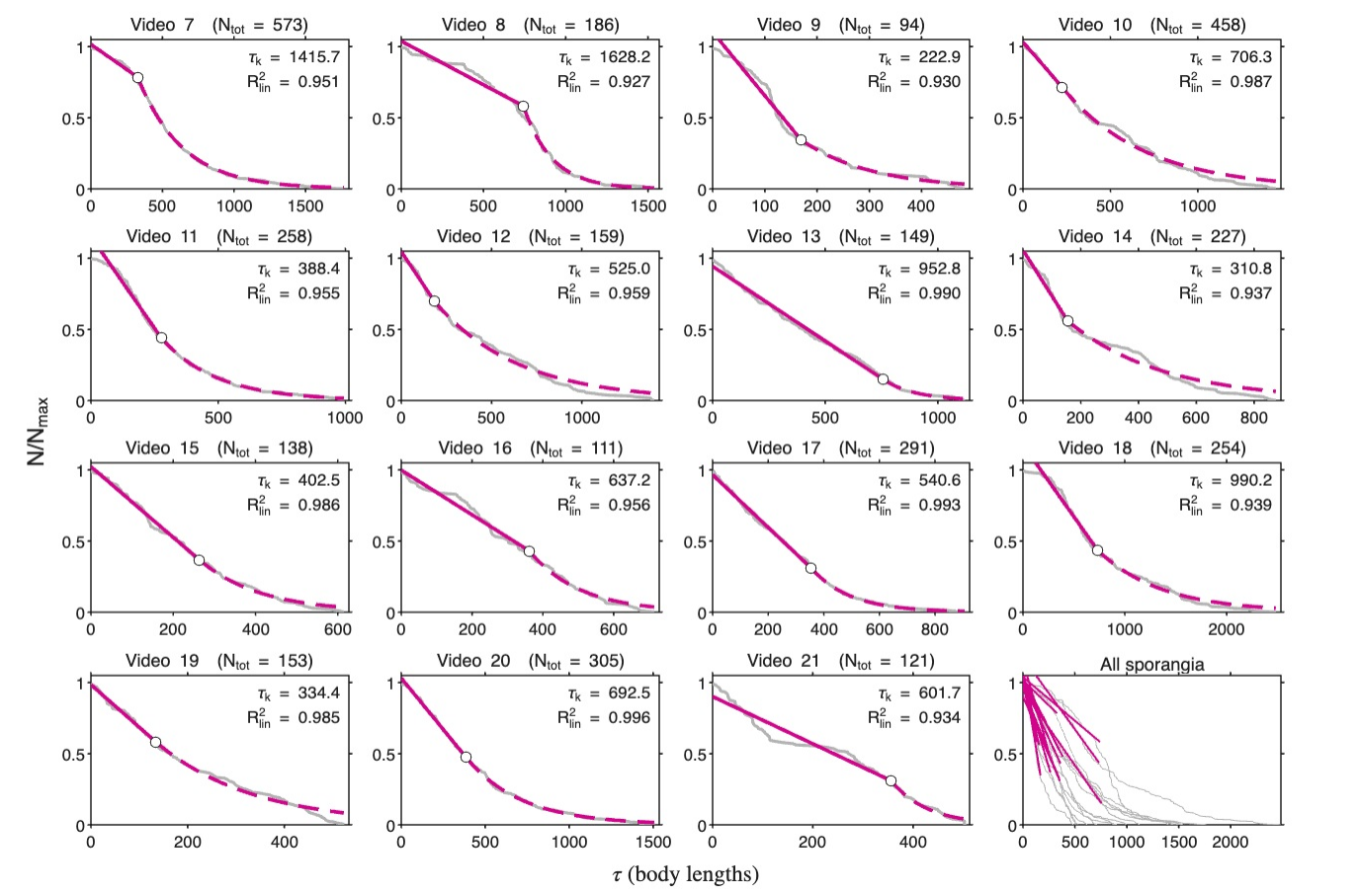}

\caption{Linear--exponential fits of the experimental escape kinetics. Each panel corresponds to one sporangium (video); $N_{\mathrm{max}}$ is the total number of recorded escapes. Grey lines show the fraction of parasites remaining inside the sporangium, $N/N_{\max}$, versus the advective time $\tau$, i.e. the number of body lengths swum (Eq. (S1), $\ell_{\mathrm{exp}} = 5.46\,\mu\mathrm{m}$). Magenta solid lines show the linear regime and magenta dashed lines the exponential regime of Eq.~\eqref{eq:exp_piecewise_model}. Open circles mark the transition between the two regimes. Each panel reports the characteristic advective scale $\tau_{\mathrm{lin},k}$=1/$|m_k|$ and the coefficient of determination of the linear regime, $R^2_{\mathrm{lin}}$. The last panel superimposes all experimental curves (grey) with their linear fits (magenta), each drawn up to its transition point.} \label{fig:ExperimentalFits} \end{figure}

The slope of the linear regime defines a characteristic advective scale for each sporangium,
\begin{equation}
  \tau_{\mathrm{lin},k} = \frac{1}{|m_k|},
\end{equation}
expressed in body lengths.
This is the scale used in the main text, $\tau/\tau_{\mathrm{lin},k}$. The quality of the linear regime was quantified by the coefficient of determination $R^2_{\mathrm{lin}}$, computed only over the points with $\tau\leq \tau_{\mathrm{transition}}$. The individual fits are shown in Fig.~\ref{fig:ExperimentalFits}.

\section{Determining collective states inside the sporangium}

The local structural properties of the active system were characterized by calculating the probability density functions
(PDFs) of the local number density, nematic order parameter, and
polar order parameter. The analysis was performed in a time window at which the MIPS-like condensate was formed, so during the linear decay of the escaping kinetics mentioned in the main text. The local
observables were evaluated for each particle in each sampled
configuration, and their distributions were constructed by pooling
the resulting values over the analyzed simulation frames.

\paragraph{2D Local density.}To characterize the spatial organization of the active particles along
the inner surface of the sporangium, we calculate the local number-density
distribution in a two-dimensional representation of the confining
geometry. This approach is motivated by the fact that the particles
predominantly move close to the inner surface of the sporangium, such that
their spatial organization is more naturally characterized in terms of
surface-associated density fluctuations than by their three-dimensional
number density alone.

For each configuration, particle positions are first expressed relative
to the center of the spherical sporangium. Let $\mathbf{r}_i$ denote the
position of particle $i$ relative to this center, and let $R$ be the
radius of the confining sphere. The radial projection onto the spherical
surface is defined as
\begin{equation}
    \mathbf{r}_i^{\,s}
    = R \frac{\mathbf{r}_i}{|\mathbf{r}_i|}.
    \label{eq:radial_surface_projection}
\end{equation}
The resulting surface positions are then mapped onto a plane using a
Lambert azimuthal equal-area projection. Choosing the positive $z$ axis
as the projection axis, the projected coordinates are
\begin{equation}
    x_i^{\mathrm{L}}
    = 2R\sin\left(\frac{\theta_i}{2}\right)\cos\phi_i,
    \qquad
    y_i^{\mathrm{L}}
    = 2R\sin\left(\frac{\theta_i}{2}\right)\sin\phi_i,
    \label{eq:lambert_projection}
\end{equation}
where $\theta_i$ and $\phi_i$ are the polar and azimuthal angles of
$\mathbf{r}_i^{\,s}$, respectively. The projected coordinates lie within
a disk of radius $2R$. Because the Lambert projection is equal-area,
surface-area elements on the sphere are mapped to planar area elements
without a position-dependent area distortion. The projection therefore
provides a convenient representation for analyzing density variations
over the spherical surface. Although surface areas are preserved, planar
distances are not generally equal to geodesic distances on the sphere;
the neighborhood analysis below is consequently performed 
in the projected coordinate system.

\begin{figure}[htbp]
\centering
\includegraphics[width=0.6\textwidth]{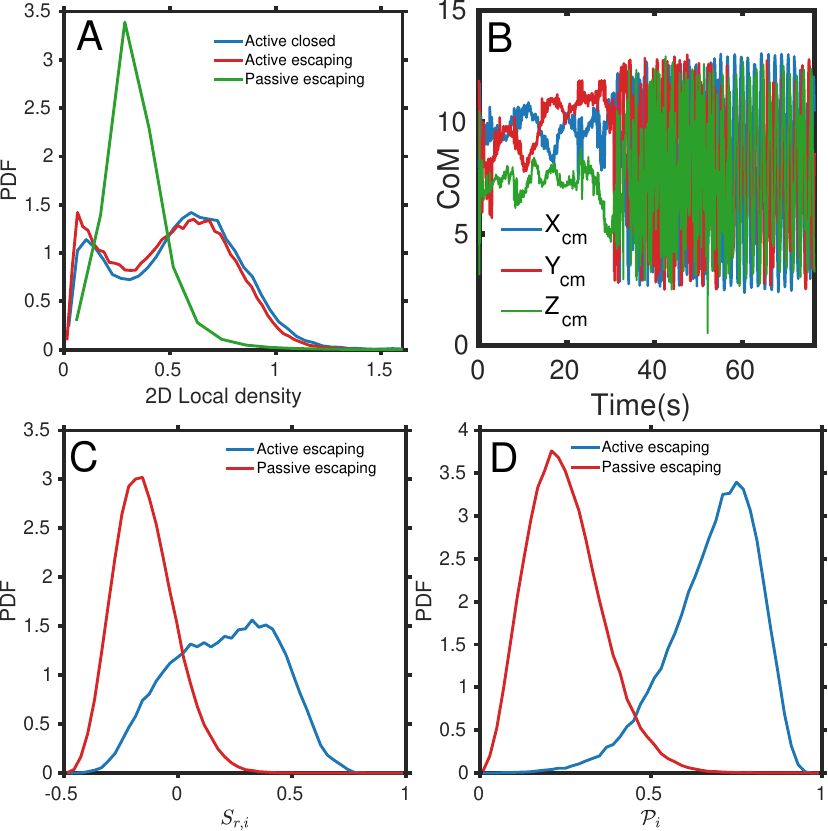}
\caption{Structural and dynamical characterization of the condensate and the escaping particles.
\textbf{A.} Probability density distributions (PDFs) of the local two-dimensional density for active particles in the closed (blue) and escaping (red) configurations, compared with passive particles (green). The two-peaked distributions observed for the active system reflect the coexistence of low- and high-density phases, characteristic of MIPS. \textbf{B.} Time evolution of the condensate centre of mass (CoM), showing its localization within the sporangium and fluctuations around a mean position.  \textbf{C.} Distributions of the local radial nematic order parameter, $S_{r,i}$, and \textbf{D.} local polarization, $P_i$, for active and passive escaping particles. The high local nematic and polar order within the condensate arises from the internal organization of the active ellipsoids, which become effectively trapped by the combination of persistent wall-directed orientations induced by the aligning torque, spherical confinement, and cell--cell steric interactions. Consequently, particles within the condensate exhibit slow motion, allowing the dense phase to remain localized despite fluctuations in its position.}
\label{fig:DeterminingMIPS}
\end{figure}

\begin{figure}[htbp]
\centering
\includegraphics[width=0.6\textwidth]{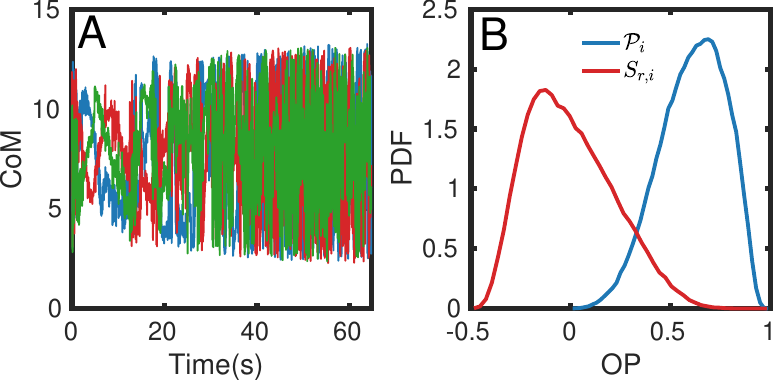}
\caption{Characterization of the flocking state of active ellipsoids within the sporangium  $\phi_0 = 0.4$, $K_W/\epsilon_0 = 0$ and $F_{\mathrm{drag}}\sigma_0/\epsilon_0 = 50$ .
\textbf{A.} Time evolution of the condensate centre of mass (CoM), showing its dynamical motion within the sporangium during the flocking regime. \textbf{B.} Probability density distributions (PDFs) of the local polar order parameter, $P_i$, and local radial nematic order parameter, $S_{r,i}$, characterizing the orientational organization of the active ellipsoids. The pronounced peak of the polar order distribution at high values reveals the strong collective alignment of the active particles, consistent with a flocking state. Visual inspection of the simulation trajectories shows that a large cluster of highly aligned ellipsoids moves coherently along the inner surface of the sporangium, collectively exploring the boundary in search of the operculum. Free-swimming particles coexist with the flocking cluster and explore the sporangium through tangential motion along its surface. As particles escape, the large flock progressively shrinks and often fragments into smaller flocks. The accompanying Supplementary Video 6 illustrates the formation and evolution of this collective state.}
\label{fig:Flocking}
\end{figure}

The local density is estimated from the two-dimensional Voronoi
tessellation constructed from the projected particle positions
$\mathbf{q}_i=(x_i^{\mathrm{L}},y_i^{\mathrm{L}})$. In this tessellation,
each particle is associated with a Voronoi cell containing all planar
points closer to that particle than to any other particle. Two particles
are considered Voronoi neighbours when their cells share an edge. Let
$\mathcal{N}^V_i$ denote the set of Voronoi neighbours of particle $i$,
and let $A_i^{\mathrm{loc}}$ be the local area assigned to its
neighbourhood. The Voronoi-neighbour local number density is defined as
\begin{equation}
    \rho_i^{V}
    = \frac{n_i^{\mathrm{V}}}{A_i^{\mathrm{loc}}},
    \label{eq:voronoi_local_density}
\end{equation}
where $n_i^{\mathrm{V}}$ is the number of particles in the selected
local neighbourhood, determined from the Voronoi adjacency graph.
The local area is estimated from the characteristic distance to the
most distant Voronoi neighbour and is corrected for overlap with the
projected confining disk. Specifically, if $a_i$ is the characteristic
neighbourhood radius and
$d_i=|\mathbf{q}_i|$ is the distance of the target particle from the
center of the projected disk, the accessible area is
\begin{equation}
    A_i^{\mathrm{loc}}
    = A_{\mathrm{int}}(a_i,d_i;2R),
    \label{eq:accessible_projected_area}
\end{equation}
where $A_{\mathrm{int}}$ denotes the area of intersection between a
circle of radius $a_i$ centered at distance $d_i$ from the disk center
and the projected disk of radius $2R$. This correction avoids
underestimating the local density near the boundary simply because
part of the nominal neighbourhood lies outside the accessible domain.

The Voronoi-based approach is particularly suitable for this analysis
because it defines neighbourhoods from the local geometry of the particle
configuration, rather than imposing a fixed interaction radius.

Voronoi adjacency identifies immediate geometrical
neighbours and adapts to the local arrangement of particles. This makes
it a useful complementary measure for detecting spatial heterogeneity
and distinguishing dense and dilute regions without selecting an
arbitrary cutoff distance.

\paragraph{3D Voronoi neighbours.}
The local neighbourhood of each particle was determined from the three-dimensional
Voronoi tessellation of the positions of all particles in the system. For a particle
\(i\), located at \(\mathbf{r}_i\), its Voronoi cell is defined as
\begin{equation}
\mathcal{V}_i =
\left\{
\mathbf{r}\in\mathbb{R}^3:
|\mathbf{r}-\mathbf{r}_i|
\leq
|\mathbf{r}-\mathbf{r}_j|,\ \forall j\neq i
\right\}.
\end{equation}
Two particles \(i\) and \(j\) were considered Voronoi neighbours if their cells
shared a two-dimensional face. Accordingly, the neighbourhood of particle \(i\)
was defined as
\begin{equation}
\mathcal{N}_i =
\left\{j\neq i:
\mathcal{V}_i\cap\mathcal{V}_j
\text{ shares a face}
\right\}.
\end{equation}
The resulting neighbour lists were used to evaluate local structural observables
from the particles belonging to each neighbourhood.

\paragraph{Local radial nematic order parameter}
\label{sec:radial_nematic_order}

To characterize the orientational organization of the active particles
with respect to the spherical confinement, we calculate the local radial
nematic order parameter. This observable quantifies the extent to which
particle orientations preferentially align parallel or perpendicular to
the radial direction pointing from the center of the sporangium towards
the confining surface.

For a particle $i$ located at position $\mathbf{r}_i$ relative to the
center of the sporangium, the positive radial unit vector is defined as
\begin{equation}
    \hat{\mathbf{r}}_i
    = \frac{\mathbf{r}_i}{|\mathbf{r}_i|}.
    \label{eq:positive_radial_direction}
\end{equation}
Let $\mathbf{u}_j$ denote the normalized orientation vector of particle
$j$, and let $\mathcal{N}_i$ be the 3D Voronoi neighbourhood of particle $i$.
The local radial nematic order parameter is calculated as
\begin{equation}
    S_{r,i}
    = \frac{1}{\mathcal{N}_i}
    \sum_{j\in\mathcal{N}_i}
    P_2\left(\mathbf{u}_j\cdot\hat{\mathbf{r}}_i\right),
    \label{eq:local_radial_nematic}
\end{equation}
where $P_2(x)=(3x^2-1)/2$ is the second Legendre polynomial.
Equivalently, writing $\cos\theta_{ij}=\mathbf{u}_j\cdot
\hat{\mathbf{r}}_i$, the order parameter can be expressed as
\begin{equation}
    S_{r,i}
    = \frac{1}{\mathcal{N}_i}
    \sum_{j\in\mathcal{N}_i}
    \frac{3\cos^2\theta_{ij}-1}{2},
    \label{eq:local_radial_nematic_explicit}
\end{equation}
where $\theta_{ij}$ is the angle between the orientation of particle
$j$ and the positive radial direction defined by the position of the
target particle $i$.

By construction, $S_{r,i}$ lies between $-1/2$ and $1$. A value
$S_{r,i}=1$ corresponds to perfect radial alignment, for which the
particle orientations are parallel or antiparallel to the radial
direction. A value $S_{r,i}=-1/2$ corresponds to orientations
perpendicular to the radial direction, whereas $S_{r,i}=0$ indicates
zero second-rank radial nematic order. Because the expression depends
on the squared scalar product, it is invariant under reversal of the
orientation vectors and therefore measures nematic rather than polar
alignment.

The radial direction is
defined separately for each target particle, while the orientations of
the neighbouring particles are projected onto that target-specific
direction. The calculation is performed separately for the complete
particle population, the largest cluster, and the remaining
particles.

\paragraph{Local polar order.}
To distinguish nematic alignment from collective polar alignment,
the local polar order parameter was calculated as
\begin{equation}
    \mathcal{P}_i =
    \left|
    \frac{1}{\mathcal{N}_i}
    \sum_{j\in\mathcal{N}_i}
    \mathbf{u}_j
    \right|.
    \label{eq:local_polar_order}
\end{equation}
The polar order parameter measures the magnitude of the local mean
orientation and ranges from zero to unity. In contrast to $S_{r,i}$,
it distinguishes parallel from antiparallel orientations. Local orientational observables were retained only
when at least three valid orientation vectors were available in the neighbourhood of each particle. $\mathcal{N}_i$ is the 3D Voronoi neighborhood of particle $i$.

\pagebreak

\section{Emptying times: one operculum vs multiple opercula}

\begin{figure}[htbp]
\centering
\includegraphics[width=0.5\textwidth]{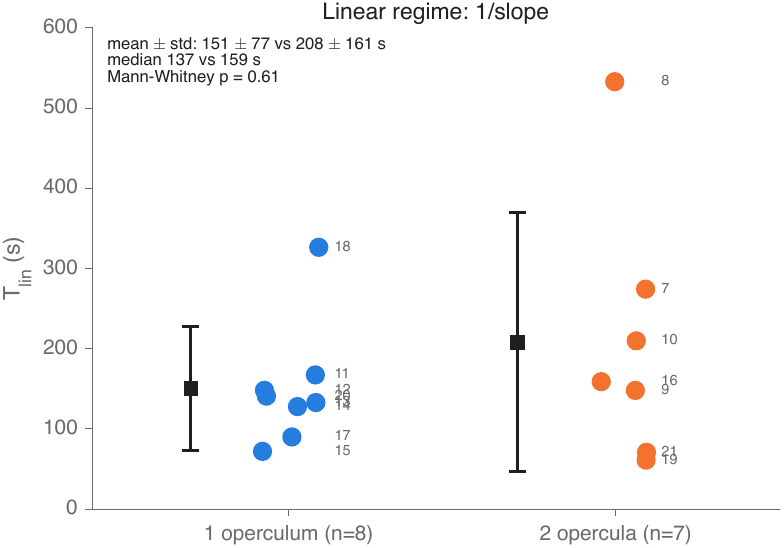}
\caption{Comparison between the slopes of the linear regime for experiments with one and multiple opercula. This analysis reveals that the sporangia do not empty appreciably faster when multiple opercula are opened.}
\label{fig:One_OpvsMult_Op}
\end{figure}
